\documentclass[%
 reprint,
 superscriptaddress,
 bibnotes,
 amsmath,
 amssymb,
 aps,
 prl,
 floatfix,
]{revtex4-2}

\usepackage{graphicx}
\usepackage{newtxtext,newtxmath}
\usepackage{bm}
\usepackage{color}
\usepackage{braket}
\usepackage{siunitx}
\usepackage{comment}
\usepackage{caption}

\begin{document}

\title{Odd-parity chiral magnons probed by circularly polarized x-rays}

\author{Shoya Sakamoto}
\email[]{shoya.sakamoto.e1@tohoku.ac.jp}
\affiliation{Institute for Materials Research, Tohoku University, Sendai 980-8577, Japan}
\affiliation{Center for Science and Innovation in Spintronics, Tohoku University, Sendai 980-8577, Japan}

\author{Masataka Kawano}
\email[]{masatakakawano@g.ecc.u-tokyo.ac.jp}
\affiliation{Department of Basic Science, University of Tokyo, Tokyo 153-8902, Japan}

\author{Hidetoshi Masuda}
\affiliation{Institute for Materials Research, Tohoku University, Sendai 980-8577, Japan}
\affiliation{Center for Science and Innovation in Spintronics, Tohoku University, Sendai 980-8577, Japan}

\author{Kohei Yamamoto}
\affiliation{NanoTerasu Center, National Institutes for Quantum Science and Technology, 468-1, Aoba, Aramaki, Aoba-ku, Sendai, Miyagi, 980-8572, Japan}

\author{Masaki Ishida}
\affiliation{Institute for Materials Research, Tohoku University, Sendai 980-8577, Japan}

\author{Varun K. Kushwaha}
\affiliation{Institute for Materials Research, Tohoku University, Sendai 980-8577, Japan}

\author{Takumi Yamazaki}
\affiliation{Institute for Materials Research, Tohoku University, Sendai 980-8577, Japan}

\author{Hiroki Suga}
\affiliation{Japan Synchrotron Radiation Research Institute (JASRI), 468-1, Aramaki Aza Aoba, Sendai, Miyagi, 980-8572, Japan}

\author{Daniel Foster}
\affiliation{Japan Synchrotron Radiation Research Institute (JASRI), 468-1, Aramaki Aza Aoba, Sendai, Miyagi, 980-8572, Japan}

\author{Rei Tanabe}
\affiliation{Japan Synchrotron Radiation Research Institute (JASRI), 468-1, Aramaki Aza Aoba, Sendai, Miyagi, 980-8572, Japan}

\author{Kenta Amemiya}
\affiliation{Institute of Materials Structure Science, KEK, Ibaraki 305-0801, Japan}

\author{Jun Miyawaki}
\affiliation{NanoTerasu Center, National Institutes for Quantum Science and Technology, 468-1, Aoba, Aramaki, Aoba-ku, Sendai, Miyagi, 980-8572, Japan}

\author{Chisa Hotta}
\affiliation{Department of Basic Science, University of Tokyo, Tokyo 153-8902, Japan}

\author{Yoshinori Onose}
\affiliation{Institute for Materials Research, Tohoku University, Sendai 980-8577, Japan}
\affiliation{Center for Science and Innovation in Spintronics, Tohoku University, Sendai 980-8577, Japan}

\author{Takeshi Seki}
\affiliation{Institute for Materials Research, Tohoku University, Sendai 980-8577, Japan}
\affiliation{Center for Science and Innovation in Spintronics, Tohoku University, Sendai 980-8577, Japan}
\affiliation{International Center for Synchrotron Radiation Innovation Smart (SRIS), Tohoku University, Sendai 980-8577, Japan}

\author{Hakuto Suzuki}
\email[]{hakuto.suzuki@tohoku.ac.jp}
\affiliation{Frontier Research Institute for Interdisciplinary Sciences (FRIS), Tohoku University, Sendai 980-8578, Japan}
\affiliation{Institute of Multidisciplinary Research for Advanced Materials (IMRAM), Tohoku University, Sendai 980-8577, Japan}

\date{\today}
\begin{abstract}

Magnetic orders that break spatial inversion symmetry can host odd-parity spin splitting of electronic bands, as inferred from transport measurements in a chiral spin-ordered metal. 
A similar odd-parity chiral splitting is also expected for collective spin excitations, but this  remains experimentally unverified. 
Here, using circularly-polarized x-rays in resonant inelastic x-ray scattering, we observe a circular dichroic response in the magnon spectra of the itinerant helimagnet MnAu$_2$, which reverses sign upon switching the helimagnetic chirality. 
The linear-spin-wave theory reproduces this behavior and attributes it to the chirality-selective excitation of counter-rotating magnon modes. The dichroism is supported by a momentum transfer from circularly polarized photons to the collective rotational motion of the magnetic moments, enabling the direct interplay of photon helicity, chiral splitting of magnons, and ground-state chirality. 
Our results establish itinerant helimagnets as a controllable platform for odd-parity magnons and open a route toward chiral spintronics and magnonics based on noncollinear magnets.

\end{abstract}
\maketitle

\newcounter{Fig1}
\setcounter{Fig1}{1}
\newcounter{nonrec}
\setcounter{nonrec}{1}
\newcounter{XRDfig}
\setcounter{XRDfig}{1}
\newcounter{nonrecip}
\setcounter{nonrecip}{3}
\newcounter{2drixs}
\setcounter{2drixs}{4}
\newcounter{hvdep}
\setcounter{hvdep}{5}
\newcounter{tdep}
\setcounter{tdep}{6}

Spin splitting of electronic bands in momentum space occurs under the symmetry constraints of magnetic orders in solids \cite{Smejkal.L_etal.Nat.-Rev.-Mater.2022}. The introduction of altermagnetism \cite{Ahn.K_etal.Phys.-Rev.-B2019,Naka.M_etal.Nat.-Commun.2019,Smejkal.L_etal.Phys.-Rev.-X2022,Jungwirth.T_etal.Nature2026} and the associated spin-group classification of magnetic symmetries \cite{Smejkal.L_etal.Phys.-Rev.-X2022_1,Watanabe.H_etal.Phys.-Rev.-B2024,Xiao.Z_etal.Phys.-Rev.-X2024,Chen.X_etal.Phys.-Rev.-X2024,Jiang.Y_etal.Phys.-Rev.-X2024} have highlighted the possibility of sizable spin splitting without relying on relativistic spin-orbit coupling \cite{Hayami.S_etal.J.-Phys.-Soc.-Jpn.2019}. Such nonrelativistic spin splitting can generate spin currents with polarizations distinct from those in conventional spin Hall systems \cite{Gonzalez-Hernandez.R_etal.Phys.-Rev.-Lett.2021,Bose.A_etal.Nat.-Electron.2022,Karube.S_etal.Phys.-Rev.-Lett.2022,Bai.H_etal.Phys.-Rev.-Lett.2022}, making altermagnets promising candidates for spintronic applications \cite{Bai.L_etal.Adv.-Funct.-Mater.2024,Song.C_etal.Nat.-Rev.-Mater.2025,Jungwirth.T_etal.Nat.-Phys.2026}.

Within the nonrelativistic collinear setting, however, spin splitting in ferromagnets and altermagnets is necessarily \textit{even} under momentum inversion. By contrast, noncollinear magnets can exhibit an \textit{odd-parity} spin splitting that changes sign under $\bm{k}\rightarrow-\bm {k}$ \cite{Hellenes.A_etal.2024,Mayo.A_etal.Proc.-Natl.-Acad.-Sci.-U.S.A.2025,Song.Q_etal.Nature2025,Yamada.R_etal.Nature2025,Cheng.E_etal.Nature2026}. In the initial proposal, such a splitting arises when magnetic order breaks spatial inversion  symmetry while preserving the combined symmetry of time reversal and a fractional translation ([$\mathcal{T}||\tau$]) \cite{Neumann.R_etal.2026}. Subsequently, it was shown that a broader class of spin-group symmetry can also support odd-parity magnetism, even in the absence of $[\mathcal{T}||\tau]$ symmetry \cite{Luo.X_etal.Newton2026}.   
Importantly, these symmetry guidelines are not restricted to electronic bands but also applicable to collective spin excitations, which leads to an odd-parity energy splitting between magnon modes of opposite chirality \cite{Neumann.R_etal.2026,Du.Q_etal.2026,Zhang.P_etal.2026,Eto.R_etal.Phys.-Rev.-Lett.2026}. 
However, these symmetry criteria alone do not guarantee sizable odd-parity magnon splitting in real materials. 
A key question is therefore whether odd-parity magnets can host a pronounced magnon chirality with a sufficiently large energy splitting accessible to experimental probes.

\begin{figure*}
\makebox[\textwidth][c]{\includegraphics[width=180mm]{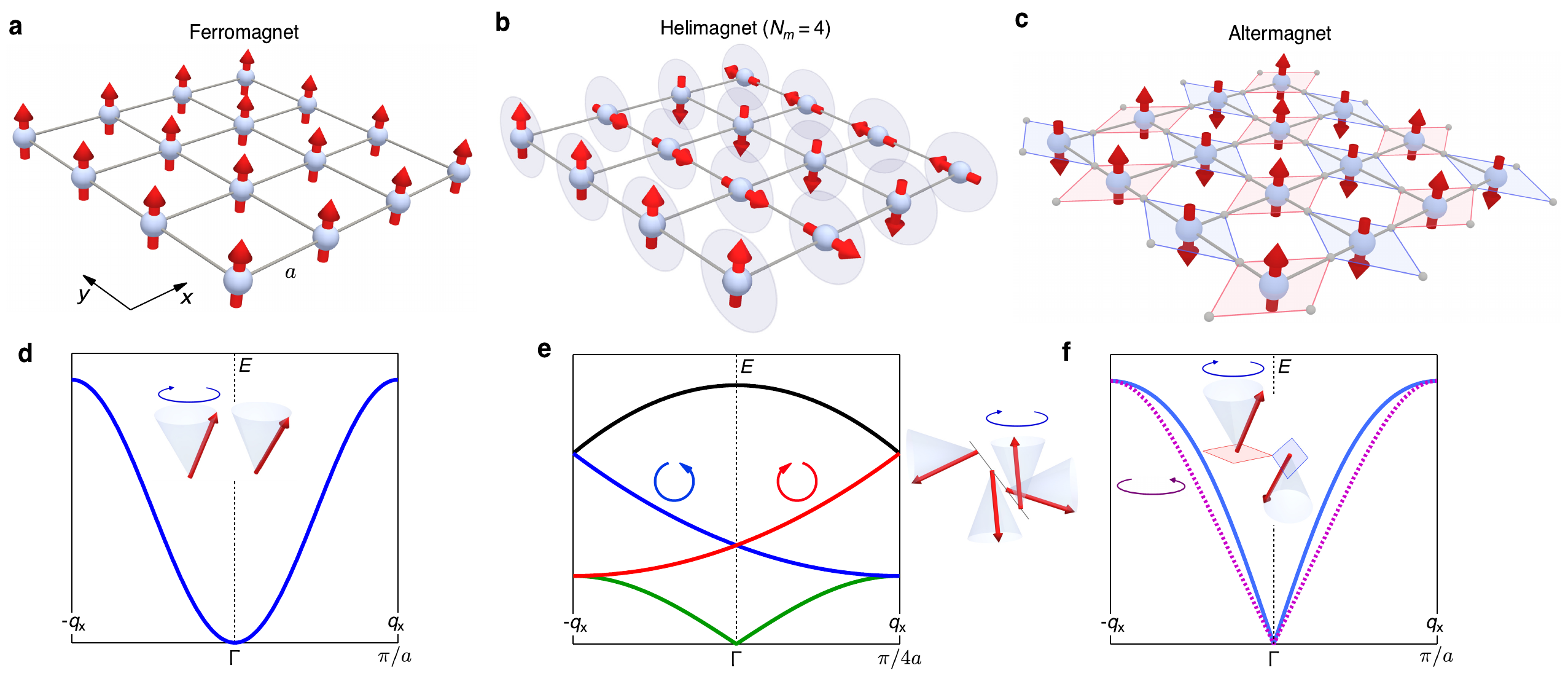}}
\caption{\textbf{Chiral magnons in different magnetic orders.} \textbf{a}-\textbf{c}, Schematic magnetic structures of (\textbf{a}) a ferromagnet, (\textbf{b}) a helimagnet with a magnetic period of $N_{\mathrm{m}}=4$, and (\textbf{c}) an altermagnet. \textbf{d}-\textbf{f}, Corresponding magnon dispersions along the $q_x$ direction. The spin precession patterns of blue eigenmodes are also shown. In the ferromagnet (\textbf{d}), the uniform magnetization yields a single chiral magnon mode. In the helimagnet with $N_{\mathrm{m}}=4$ (\textbf{e}), folding into the magnetic Brillouin zone yields four magnon branches classified by their phase windings. The middle two branches (red and blue) have spin precession patterns where the net magnetization rotates in the opposite directions around the $x$ axis, and exhibit odd-parity energy splitting. In the altermagnet (\textbf{f}), the two modes with opposite precession directions exhibit an even-parity splitting whose sign changes under the real-space rotation relating the magnetic sublattices.}
\label{Fig1}
\end{figure*}

Figure \ref{Fig1} illustrates how chiral magnon modes appear in prototypical magnetic orders on a $4\times4$ square lattice that exhibit spin splitting of electronic bands with different symmetries. 
In a ferromagnet ($\mathbf{a}$), the magnetic moments are parallel and show a coherent precession, producing a single chiral magnon mode ($\mathbf{d}$). 
In a helimagnet ($\mathbf{b}$), which is our platform, the magnetic unit cell including four magnetic sites ($N_m=4$) generates four magnon branches in the folded magnetic Brillouin zone ($\mathbf{e}$).
The middle two branches have eigenmodes whose net magnetization rotates in opposite directions around the propagation direction of the helical order, whose energy splitting is odd-parity under $\bm{q}\rightarrow -\bm{q}$. 
In a collinear altermagnet ($\mathbf{c}$), magnon modes with the opposite precession directions exhibit an even-parity splitting whose sign changes under the real-space rotation relating the two magnetic sublattices ($\mathbf{f}$) \cite{Smejkal.L_etal.Phys.-Rev.-Lett.2023}.

\begin{figure}
\includegraphics[width=89mm]{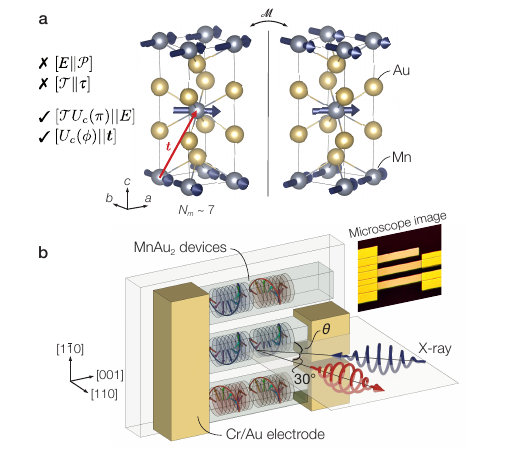}
\caption{\textbf{Odd-parity magnet MnAu$_2$ with switchable helimagnetic chirality.}
\textbf{a}, Crystal and magnetic structures of an itinerant helimagnet MnAu$_2$. MnAu$_2$ has an incommensurate magnetic period of approximately $N_m\sim7$, which breaks the inversion ($[E||\mathcal{P}]$) symmetry and a combined symmetry of time-reversal and a fractional translation ([$\mathcal{T}||\tau$]). The odd-parity magnetism is realized by the combination of $[\mathcal{T}U_c(\pi)||E]$ and $[U_c(\phi)||\bm{t}]$ symmetry operations. The mirror ($\mathcal{M}$) operation relates the two helimagnetic states with opposite chiralities.
\textbf{b}, Three MnAu$_2$ devices and the scattering geometry for the resonant inelastic x-ray scattering (RIXS) experiment. The top device is racemic without chirality control, while the middle and bottom devices are chirality-controlled with opposite helicities, by simultaneously applying a current and a magnetic field in antiparallel and parallel configurations, respectively. The angle between the incident and outgoing x-rays is kept at 30$^\circ$ (scattering angle of 150$^\circ$). The in-plane component of the momentum transfer is scanned by changing the sample angle $\theta$. The photograph of the devices is also shown in the upper right.}
\label{Fig2}
\end{figure}

Here, we make a direct observation of odd-parity chiral magnons in an itinerant helimagnet MnAu$_2$ \cite{Hall.E_etal.Acta-Cryst.1959} by employing circularly polarized x-ray photons. 
The crystal structure of MnAu$_2$ belongs to the centrosymmetric space group $I4/mmm$, 
and the helimagnetic order develops along the $c$ axis, whose left- and right-handed chiral states are related by the mirror ($\mathcal{M}$) operation (Fig. \ref{Fig2}a).
The reported N\'eel temperature is above room temperature ($T_{\rm N}\sim$ 360 K), and the helical pitch of 3.1 nm, corresponding to a helical wavevector of $\bm{q} = (0, 0, 0.28)$ in the reciprocal lattice units (r.l.u.) and a magnetic period of $N_m\sim7$, is observed \cite{Herpin1961}. As this incommensurate helimagnetic order breaks both inversion ($[E||\mathcal{P}]$) and $[\mathcal{T}||\tau]$ symmetries, MnAu$_2$ is outside the definition of ``$p$-wave magnets" in Ref. \cite{Hellenes.A_etal.2024}. However, its odd-parity nature arises from the coplanar arrangement of helical spins with preserved $[\mathcal{T}U_c(\pi)||E]$ and $[U_c(\phi)||\bm{t}]$ symmetries \cite{Luo.X_etal.Newton2026}, where $U_c(\pi)$ and $U_c(\phi)$ are spin-space rotations around the $c$ axis by $\pi$ and helical angle $\phi$, respectively (see Supplementary Information). 

Resonant inelastic x-ray scattering (RIXS), which probes excitations using x-rays tuned to the absorption edges of specific elements, provides a powerful tool for investigating magnetic excitations \cite{Ament.L_etal.Rev.-Mod.-Phys.2011,Groot.F_etal.Nat.-Rev.-Methods-Primers2024,Mitrano.M_etal.Phys.-Rev.-X2024}. 
Its circular dichroism (RIXS-CD) is directly sensitive to the breaking of the $\mathcal{M}$ symmetry with respect to the scattering plane, which interchanges left- and right-circular polarizations \cite{Takegami.D_etal.Phys.-Rev.-Lett.2025,Furo.M_etal.Phys.-Rev.-B2025}. Furthermore, circularly polarized x-rays carry angular momentum of $\pm\hbar$, allowing selective excitation of collective modes with finite angular momentum. These capabilities have been exploited to detect chiral phonons in quartz \cite{Ueda.H_etal.Nature2023} and to distinguish magnetic domains in altermagnets \cite{Takegami.D_etal.Phys.-Rev.-Lett.2025,Biniskos.N_etal.Nat.-Commun.2025}. The odd-parity chiral magnon splitting observed here with RIXS-CD stands in contrast to those in altermagnets revealed by inelastic neutron scattering (INS) \cite{Liu.Z_etal.Phys.-Rev.-Lett.2024,Faure.Q_etal.Science2026}, in the types of chiral modes and the degree of splittings.

We grew a 100-nm-thick [110]-oriented MnAu$_2$ thin film on an $m$-plane (10$\bar{1}$0) ScMgAlO$_4$ substrate and capped it with a 2-nm-thick Pt layer (Methods and Extended Data Fig. \arabic{XRDfig}a) by dc magnetron sputtering. X-ray diffraction measurements confirm the epitaxial relationship between the film and the substrate, with the MnAu$_{2}$ $c$-axis lying in-plane and the [110] direction pointing out-of-plane (Extended Data Fig. \arabic{XRDfig}b-e). The basic magnetic properties of the film were characterized by vibrating sample magnetometry (VSM) (Extended Data Fig. \ref{figVSM}).
In such epitaxial thin films, the helimagnetic chirality can be selectively stabilized by simultaneously applying a magnetic field and an electric current along the in-plane $c$ direction (helical axis) \cite{Masuda.H_etal.Nat.-Commun.2024,Kimoto.Y_etal.Phys.-Rev.-Res.2026}.

We fabricated three parallel MnAu$_2$ wire devices by photolithography (Fig. \ref{Fig2}b and Methods). The top device is racemic without chirality control, while the middle and bottom devices are chirality-controlled with opposite chiralities, which were stabilized by applying an electric current ($I$) in opposite directions under an in-plane magnetic field ($H$) swept from 3 to 0 T \cite{Masuda.H_etal.Nat.-Commun.2024}. Note that the relative direction of $I$ and $H$ ($I\cdot H<0$ for the middle device and $I\cdot H>0$ for the bottom device) alone does not unambiguously determine whether the chirality is left- or right-handed; however, the sign of the RIXS-CD signals does, as we show below. Nonreciprocal transport measurements confirm the successful control of the chirality (Methods and Extended Data Fig. \arabic{nonrecip}). 

The x-ray scattering measurements were performed on the scattering plane spanned by the [110] and [001] directions of the MnAu$_2$ film. 
The $\mathcal{M}$ operation with respect to the scattering plane interchanges the right- (RCP) and left-circular polarizations (LCP) of the x-ray photons and the chirality of the helimagnetism. 
RIXS-CD is defined as the difference between the spectra collected with RCP and LCP incident x-rays, where the outgoing x-rays of both polarizations were collected with a CCD detector. 
The RIXS measurements of the three devices were performed simultaneously by utilizing the spatially-resolved measurement capability of the 2D-RIXS spectrometer, which substantially improves the efficiency of the experiment and the reliability of the comparison of RIXS-CD signals among the three devices (Methods and Extended Data Fig. \arabic{2drixs}) \cite{Miyawaki.J_etal.J.-Phys.:-Conf.-Ser.2022,Miyawaki.J_etal.Synchrotron-Radiat.-News2025,Yamamoto.K_etal.J.-Phys.:-Conf.-Ser.2025,Miyawaki.J_etal.Rev.-Sci.-Instrum.2026}. The angle between the incident and outgoing x-rays was kept at 30$^\circ$ (\textit{i.e.}, scattering angle of 150$^\circ$) to maximize the momentum transfer, and the in-plane component of the momentum transfer was scanned by changing the sample angle $\theta$. The incident photon energy was set to 640.7 eV, which enhances the low-energy excitations and coincides with the peak of the x-ray magnetic circular dichroism spectrum measured in the field-induced ferromagnetic state (Extended Data Fig. \ref{hvDep}).

\begin{figure*}
\makebox[\textwidth][c]{\includegraphics[width=180mm]{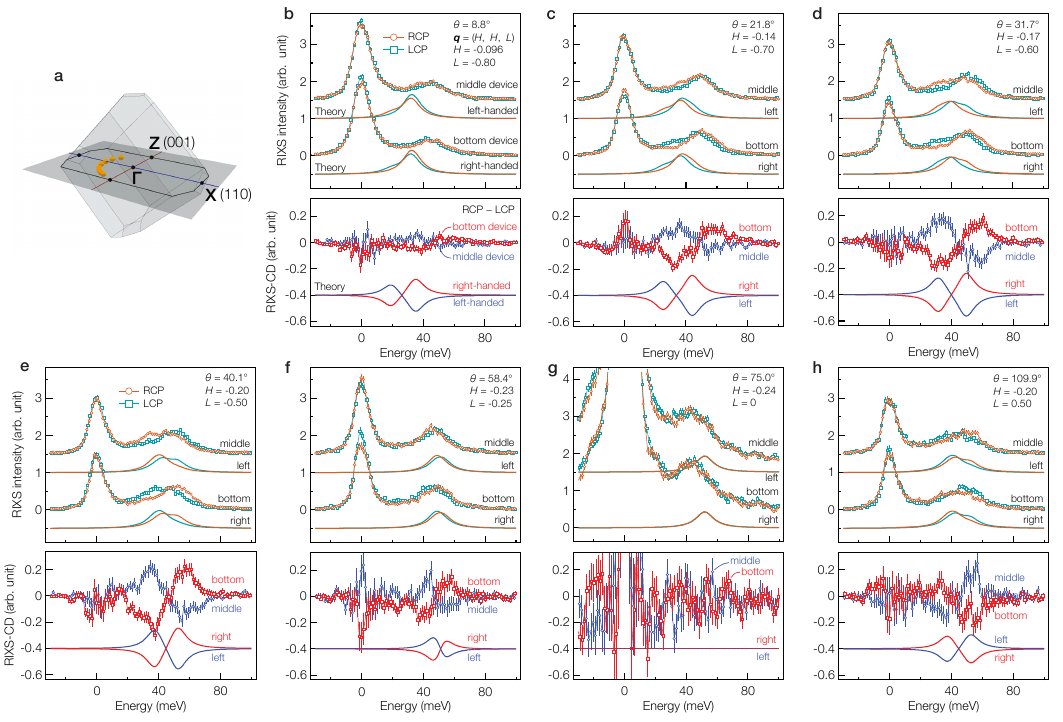}}
\caption{\textbf{RIXS-CD of chirality-controlled MnAu$_2$ devices. a}, Measurement trajectory in the nonmagnetic Brillouin zone. The measured momenta are indicated by the orange circles. \textbf{b-h}, (Top panels) RIXS spectra of MnAu$_2$ collected at different momenta for the two chirality-controlled devices. The RIXS spectra collected with the right- (RCP) and left-circularly polarized (LCP) x-rays are shown as brown circles and green squares, respectively. The solid curves show the theoretical RIXS intensities. (Bottom panels) RIXS-CD intensity, defined as the difference spectra between those collected with RCP and LCP x-rays. The solid curves show the theoretical RIXS-CD intensities.
}
\label{Fig3}
\end{figure*}

Figure \ref{Fig3}a shows the momentum transfer in the three-dimensional nonmagnetic Brillouin zone of MnAu$_2$. With the scattering angle fixed at 150$^\circ$, we perform the measurements at the momentum points (orange circles) along a curved trajectory in the plane containing the $\Gamma$, $X$, and $Z$ points. Hereafter, we express ${\bm q}=(H,H,L)$ in r.l.u. based on the tetragonal unit cell (Fig.~\ref{Fig2}a), with lattice constants $a=b=3.37$ \AA\ and $c=8.76$ \AA\ \cite{Glasbrenner.J_etal.Phys.-Rev.-B2014}.

The RIXS spectra of MnAu$_2$ collected at different momenta for the two chirality-controlled devices are shown in the top panels of Fig. \ref{Fig3}b-h. The brown circles and green squares indicate the RIXS spectra collected with the RCP and LCP x-rays, respectively. In addition to the elastic line, the spectra exhibit well-defined peaks around 50 meV, which contain multiple shoulder structures. The use of RCP and LCP modifies the spectral weight of these features, indicating a pronounced circular dichroism effect originating from chiral magnetism. Moreover, there is a clear lineshape reversal between the middle and bottom devices, reflecting the opposite helimagnetic chiralities in these two devices. The solid lines represent the corresponding theoretical RIXS spectra in the magnetic channel for the right-handed and left-handed helimagnetic states (Methods), which capture the peak energies, the circular dichroism effect, and lineshape reversal between the two helimagnetic states. In addition, the peak intensity is stronger with $\pi$ linear polarization than with $\sigma$ polarization (Extended Data Fig. \arabic{hvdep}). These results establish the magnetic origin of the observed peaks.

To better visualize the energy and momentum dependence of the dichroic effect, the RIXS-CD spectra are shown in the bottom panels of Fig. \ref{Fig3}b-h; there is a clear sign reversal between the middle and bottom devices with opposite chiralities. This behavior is consistent with the $\mathcal{M}$ operation with respect to the scattering plane, which interchanges both circular polarizations and the chirality of the helimagnetic order. For a given helimagnetic state, the RIXS-CD also depends on the momentum transfer along the $q_c$ axis: it vanishes at $\theta = 75^\circ$ ($L = 0$) and reverses sign at $\theta = 109.9^\circ$ ($L=0.5$), relative to the spectra measured at $\theta < 75^\circ$ ($L<0$). Importantly, the signal is absent in the racemic device and disappears upon approaching $T_{\rm N}$ in the controlled devices (Extended Data Fig. \arabic{tdep}), evidencing that the observed RIXS-CD originates from the chiral magnetic order in MnAu$_2$. Furthermore, the RIXS-CD spectra exhibit a sign change as a function of energy around 45 meV, indicating contributions from two magnon bands with the opposite chiralities. These experimental observations are well captured by the theoretical RIXS-CD spectra (solid lines), providing strong evidence for the chiral nature of the magnetic excitations in MnAu$_2$.

\begin{figure*}[t]
\makebox[\textwidth][c]{\includegraphics[width=180mm]{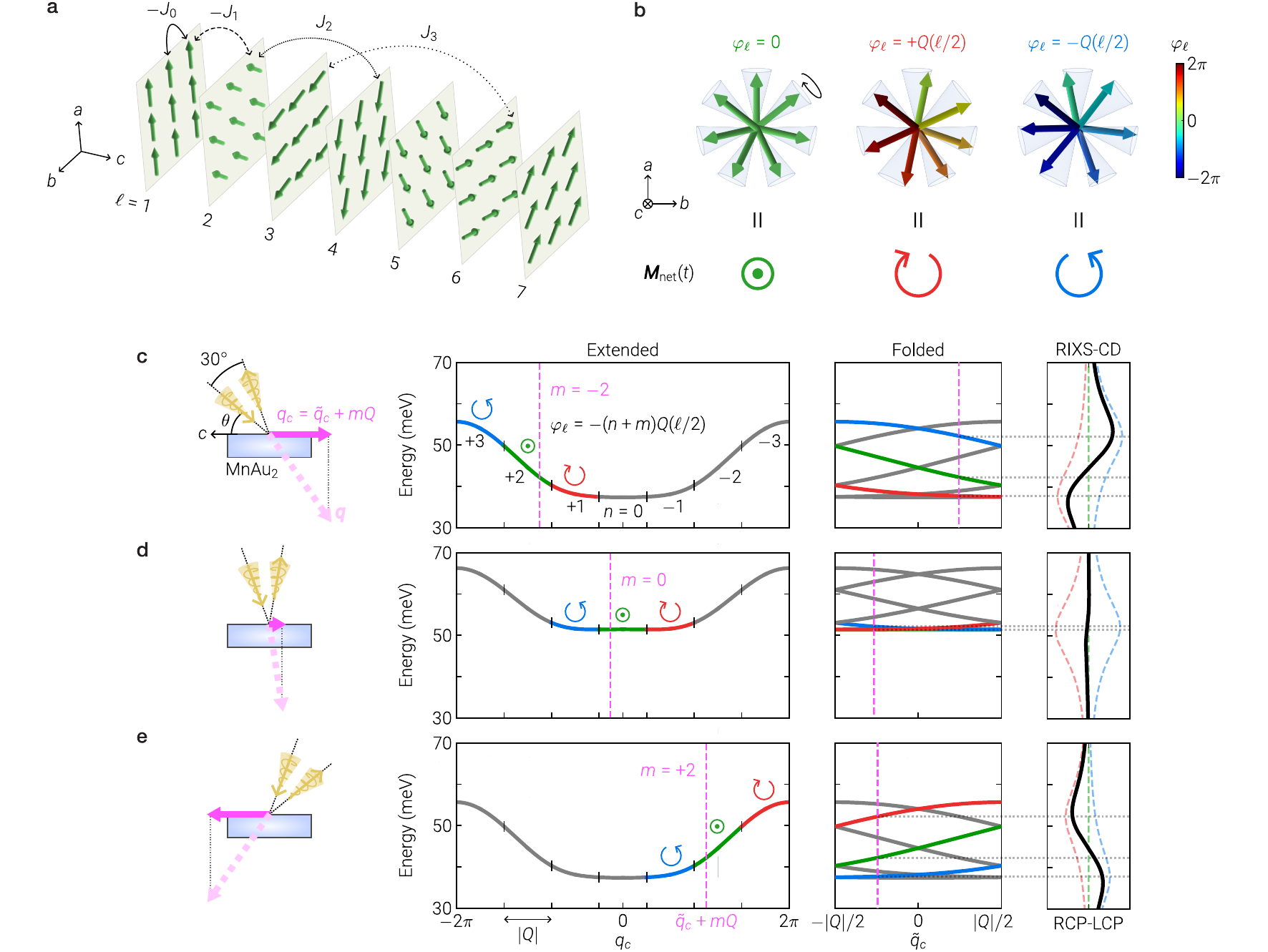}}
\caption{\textbf{Theory of RIXS-CD for MnAu$_{\bm{2}}$.} \textbf{a}, Spin configuration of the helimagnetic state and exchange couplings. \textbf{b}, Spin-precession patterns of the three magnon eigenmodes that are active in RIXS. The colors indicate the relative precession phase $\varphi_{\ell}$ in each layer. The corresponding motions of the net spin moment $\bm{M}_{\text{net}}(t)$ are also shown at the bottom. \textbf{c}-\textbf{e}, Momentum transfer along the helical axis $q_c$ (left), magnon band along $q_{c}$ in the extended-zone representation (middle), and folded magnon bands with theoretical RIXS-CD (right) for sample angles of (\textbf{c}) $\theta=40^{\circ}$, (\textbf{d}) $\theta=70^{\circ}$, and (\textbf{e}) $\theta=110^{\circ}$. The colored branches indicate the three RIXS-active eigenmodes. The remaining RIXS-inactive branches are shown in grey. The pink dashed lines indicate the momentum transfer. Colored dashed curves in the RIXS-CD show the contributions from the three active branches with lifetime broadening.}
\label{Fig4}
\end{figure*}

To microscopically describe how chiral magnons generate RIXS-CD, we employ the following effective Hamiltonian that captures the magnetic properties of MnAu$_{2}$:
\begin{align}
    \hat{H}&=\frac{1}{2}\sum_{\bm{r},\bm{r}'}J_{\bm{r},\bm{r}'}\hat{\bm{S}}_{\bm{r}}\cdot\hat{\bm{S}}_{\bm{r}'}+\Lambda\sum_{\bm{r}}(\hat{S}_{\bm{r}}^{c})^{2},
    \label{eq:H}
\end{align}
The spins $\hat{\bm{S}}_{\bm{r}}$ are aligned ferromagnetically inside the $ab$ plane, and form a helical magnetic order along the $c$ axis. We set the exchange coupling $J_{\bm{r},\bm{r}'}$ as ferromagnetic $-J_{0}$ for intralayer nearest-neighbor pairs, and competing ferro- and antiferromagnetic ones, $-J_{1}$, $J_{2}$, and $J_{3}$, for first-, second-, and third-neighbor pairs between layers (Fig.~\ref{Fig4}a). The single-ion anisotropy $\Lambda>0$ confines the spin directions within the $ab$ plane. The parameter values taken from the first-principles calculations~\cite{Udvardi.L_etal.Phys.-Rev.-B2006} stabilize the magnetic structure observed in the experiment; the helical wavevector of $Q=\pm4\pi/7$ corresponds to the experimental value of $L=0.28$ r.l.u.~\cite{Herpin1961}. We compute the RIXS intensity using the linear spin-wave theory (Methods). The calculation captures the observed RIXS-CD signal near $50~\mathrm{meV}$, including its $\theta$ dependence and sign reversal under $Q\rightarrow -Q$, as shown in Fig.~\ref{Fig3}.

The landscape of RIXS-CD is naturally explained by the handedness of the net spin precession on the helical magnetic background. The effective Hamiltonian has seven magnon eigenmodes, $\omega_{n}(\tilde{\bm{q}})$, 
labeled by $n$ ($=0,\pm1,\pm2,\pm3$) with the wave vector $\tilde{\bm{q}}$ in the magnetic Brillouin zone. These modes are reflected in the semiclassical spin dynamics of the net moment (Supplementary Information): 
\begin{align}
    \bm{M}_{\mathrm{net}}(t)&=\sum_{\ell=1}^{7}
    \begin{pmatrix}
        M_{\ell}^{a}\sin\left(\omega_{n}(\tilde{\bm{q}})t-\varphi_{\ell}\right)\\
        M_{\ell}^{b}\sin\left(\omega_{n}(\tilde{\bm{q}})t-\varphi_{\ell}\right)\\
        M^{c}\cos\left(\omega_{n}(\tilde{\bm{q}})t-\varphi_{\ell}\right)
    \end{pmatrix}
    ,
\end{align}
given by the combination of the $ab$-plane component $(M_{\ell}^{a},M_{\ell}^{b})$, whose direction changes between layers, and the $c$-axis component $M^{c}$. Here, the relative phase of the precession between layers $\ell$ ($=1,2,\ldots,7$), which we denote $\varphi_{\ell}=-nQ(\ell/2)$, plays a key role in understanding the features of RIXS-CD. Among the seven eigenmodes, only three modes with $\varphi_{\ell}=0,\pm Q(\ell/2)$ produce a net oscillating dipole moment. In these modes, spin fluctuations in different layers contribute coherently to the scattering, making them active in RIXS: the $\varphi_{\ell}=0$ mode produces a net amplitude oscillation along the $c$ axis, $\bm{M}_{\mathrm{net}}(t)\propto(0,0,\cos(\omega_{n}(\tilde{\bm{q}})t))$, and the $\varphi_{\ell}=\pm Q(\ell/2)$ modes produce net circular motions within the $ab$ plane, $\bm{M}_{\mathrm{net}}(t)\propto(\pm\cos(\omega_{n}(\tilde{\bm{q}})t),\sin(\omega_{n}(\tilde{\bm{q}})t),0)$ (Fig.~\ref{Fig4}b). The remaining four modes do not produce net dipole moments, $\bm{M}_{\mathrm{net}}(t)=\bm{0}$, and are RIXS-inactive. The two circular modes have opposite handedness and therefore couple selectively to the RCP and LCP x-rays, producing the RIXS-CD signal that reverses its sign under $Q\rightarrow-Q$.

The large energy splitting in the RIXS-CD and its $\theta$ dependence are also explained by the additional phase shift from a large momentum transfer. The momentum transfer along the $c$ axis easily exceeds the magnetic Brillouin zone and thus includes a magnetic reciprocal lattice contribution $mQ$ ($m$: integer). The reciprocal lattice vector adds a phase $\mathrm{e}^{-\mathrm{i}mQ(\ell/2)}$ to the layer $\ell$, which shifts the relative phase of the precession as $\varphi_{\ell}=-(n+m)Q(\ell/2)$. Accordingly, the RIXS-active eigenmodes are shifted, as illustrated in the extended-zone representations (Fig.~\ref{Fig4}c-e), where each interval of width $|Q|$ corresponds to a different magnon eigenmode. The three RIXS-active eigenmodes are probed at the same momentum $\tilde{\bm{q}}$ in the first magnetic Brillouin zone, as shown in the folded-zone representation, and their excitation energies determine the peak positions in the RIXS spectrum (Fig.~\ref{Fig4}c-e). The two counter-rotating modes contribute to RIXS-CD with opposite signs at widely separated energies, accounting for the observed RIXS-CD (Fig.~\ref{Fig3}), including its sign change under $q_c$ to $-q_c$, which is a signature of the odd-parity chiral splitting. 

The magnon splittings reported in altermagnets, such as MnTe \cite{Liu.Z_etal.Phys.-Rev.-Lett.2024} and MnF$_2$ \cite{Faure.Q_etal.Science2026}, are at most a few meV and have been resolved only with INS. This is because the splitting is rooted in the inequivalence of Heisenberg exchanges between distant neighbors, aided by single-ion anisotropy \cite{Liu.Z_etal.Phys.-Rev.-Lett.2024} or long-range dipolar couplings \cite{Faure.Q_etal.Science2026}. In contrast, the odd-parity chiral splitting in MnAu$_2$ is larger than 10 meV, making it accessible to RIXS-CD. Here, the two odd-parity modes instead correspond to distinct spin precession patterns within the helical magnetic unit cell (Fig. \ref{Fig4}b). As a result, the energy scale of this splitting is governed by the competing short-range Heisenberg interactions that stabilize the helimagnetism, allowing a sizable splitting on the scale of the dominant exchange energy.


More generally, spin-group theory broadens the scope of odd-parity magnetism beyond the requirement of $[\mathcal{T}||\tau]$ symmetry invoked in the original proposal of $p$-wave magnets \cite{Hellenes.A_etal.2024,Luo.X_etal.Newton2026}. For coplanar helimagnets, the more general symmetry constraints supporting odd-parity splitting remain valid for an arbitrary magnetic period (Supplementary Information). This extension substantially broadens the range of candidate materials for odd-parity magnets by including arbitrary coplanar helimagnets that are abundant in literature. The same symmetry principles apply also to magnon bands, but with different phase structures because a $2\pi$ spin rotation gives a factor of $+1$ for magnons, instead of $-1$ for electronic spinors (Supplementary Information). Our RIXS-CD measurements and symmetry analysis on MnAu$_2$ thus extend the scope of odd-parity magnetism to general coplanar helimagnets and to their magnon excitations.

The observed odd-parity magnon branches indicate that the chiral magnon wavepacket propagates nonreciprocally, which can be controlled by the helimagnetic chirality. This may provide a new tuning knob for magnonic devices, such as magnon diodes and logic elements \cite{Barman.A_etal.J.-Phys.-Condens.-Matter2021}. The coupling of these chiral magnons to circularly polarized light, in addition to the odd-parity spin splitting of the electronic bands, further broadens the potential of odd-parity magnets for spintronics and opto-magnonics exploiting magnetic chirality.

In conclusion, we have observed odd-parity chiral magnons in the itinerant helimagnet MnAu$_2$ using Mn $L_3$-edge RIXS-CD, which reveals opposite dichroic responses in devices with opposite helimagnetic chiralities. The simple description of the magnon excitations of helimagnets reproduces the experimentally measured energy and momentum dependence of RIXS-CD, identifying that the circularly-polarized x-rays allow the selective excitation of two counter-rotating magnon modes. These results establish itinerant helimagnets as a controllable platform for odd-parity magnons, and highlight the ability of RIXS-CD to probe chiral spin dynamics in noncollinear magnets.

\section*{References}
\bibliography{MnAu2}

\section*{Methods}
\noindent{\bf Sample fabrication and characterization}

100-nm-thick MnAu$_{2}$ thin films were grown on ScMgAlO$_{4}$ ($10\overline{1}0$) substrates by magnetron sputtering using Mn and Au targets at a substrate temperature of \SI{400}{\degreeCelsius}, followed by annealing for 1 h at \SI{600}{\degreeCelsius} \cite{Masuda.H_etal.Nat.-Commun.2024}. A 2-nm-thick Pt capping layer was subsequently deposited at room temperature by magnetron sputtering. Out-of-plane and in-plane x-ray diffraction measurements confirmed the epitaxial growth of MnAu$_{2}$. The MnAu$_{2}$ [001] direction lies in-plane, parallel to the ScMgAlO$_{4}$ [0001] direction, while the MnAu$_{2}$ [110] direction lies out-of-plane, parallel to the ScMgAlO$_{4}$ [$10\overline{1}0$] direction (Extended Data Fig. 1). The magnetic properties were characterized using a vibrating sample magnetometer (VSM). The magnetization curves exhibited anisotropic behavior with no remanence, consistent with a helimagnetic order (Extended Data Fig. 2).

\noindent{\bf Device fabrication and non-reciprocal transport measurements}

The thin film samples were patterned into devices consisting of three 50-$\mu$m-wide, 300-$\mu$m-long wires with 40-$\mu$m separation by maskless photolithography, Ar-ion milling, and lift-off techniques. The wire channels were oriented parallel to the helical axis (the MnAu$_2$ [001] direction). Cr (10 nm)/Au (100 nm) electrodes were deposited by ion-beam sputtering after mild Ar-ion milling to clean the surface and ensure good electrical contact between the sample and electrodes. Non-reciprocal transport measurements were performed using a physical property measurement system (VersaLab, Quantum Design). For chirality control, a dc current was applied to the wire devices while the magnetic field was swept from 3 T (ferromagnetic state) to 0 T (helimagnetic state). The simultaneous application of current and magnetic field in a parallel or antiparallel configuration constitutes a chiral perturbation. The parallel and antiparallel configurations are related by spatial inversion but not by time reversal combined with any proper rotation. This chiral perturbation selects a right-handed or left-handed helical order upon entering the helimagnetic state. By applying electric current parallel to the magnetic field in one device and antiparallel in the other, two MnAu$_2$ wires with opposite chirality were realized. To detect their chirality, an ac current with a frequency of 411 Hz was applied, and the 1$\omega$ and 2$\omega$ voltages were measured separately for the two devices using lock-in amplifiers (Extended Data Fig. 3).

\noindent{\bf RIXS measurements}

The RIXS experiments were performed using the 2D-RIXS spectrometer at the BL02U beamline of NanoTerasu \cite{Miyawaki.J_etal.J.-Phys.:-Conf.-Ser.2022,Miyawaki.J_etal.Synchrotron-Radiat.-News2025,Yamamoto.K_etal.J.-Phys.:-Conf.-Ser.2025,Yamamoto.K_etal.J.-Synchrotron-Rad.2026}. The incident x-ray energy was tuned to the Mn $L_{3}$ absorption edge ($\sim$ 641 eV). We used two circular polarizations (RCP, LCP) (Fig. \ref{Fig3}) and two linear polarizations (LH, LV) (Extended Data Fig. \arabic{hvdep}) in the RIXS measurements. The polarizations of the scattered photons were not analyzed. The x-rays were focused on a strip-shaped beam spot of 0.5 $\times$ 400 $\mu$m$^{2}$ (H $\times$ V). The scattered photons from the sample were dispersed by the grating along the horizontal direction and collected by the CCD detector at a fixed scattering angle of 150$^{\circ}$. To generate the RIXS spectra for the three MnAu$_2$ devices, the single-photon events in the CCD image within the three regions of interest with widths of 50 $\mu$m along the vertical direction are integrated, utilizing the spatial-resolving capability of the 2D-RIXS spectrometer \cite{Yamamoto.K_etal.J.-Synchrotron-Rad.2026}. The variation of photon energy of the incoming beam along the vertical direction (Extended Data Fig. \ref{2drixs}) is about 240 meV. Within this range, the variation of RIXS spectral lineshape is negligibly small, as shown by the incident-energy dependence of RIXS spectra (Extended Data Fig. \ref{hvDep}). The overall energy resolution of the 2D-RIXS spectrometer at the Mn $L_{3}$ edge was 10.7 meV, as estimated from the full width at half maximum of the non-resonant spectrum from multilayers. 
Correction of the self-absorption effect in the RIXS intensity was performed, following the procedure in Ref. \cite{Minola.M_etal.Phys.-Rev.-Lett.2015}. Since the incident and emitted x-ray energies are nearly identical within the energy range of interest, and the polarization dependence of the absorption is weak, the absorption coefficients for the incident and emitted photons are assumed to be equal. The correction then reduces to multiplying the intensity by $f = 1 + \sin\theta / \sin(\SI{150}{\degree} - \theta)$, where $\theta$ is the sample angle (Fig. \ref{Fig2}).

\noindent{\bf Theory of RIXS for magnetic excitations}

The RIXS intensity for magnetic excitations in terms of spin operators is given by~\cite{Haverkort.M_etal.Phys.-Rev.-Lett.2010}
\begin{align}
    I_{\mathrm{RIXS}}^{(X)}\propto\sum_{\bm{\epsilon}_{\mathrm{out}}}\mathrm{Im}\braket{g|\hat{R}_{\bm{q},\smash[t]{\bm{\epsilon}_{\mathrm{in}}^{(X)}},\bm{\epsilon}_{\mathrm{out}}}^{\dagger}\frac{1}{\hbar\omega+E_{g}-\hat{H}+\mathrm{i}\Gamma}\hat{R}_{\bm{q},\smash[t]{\bm{\epsilon}_{\mathrm{in}}^{(X)}},\bm{\epsilon}_{\mathrm{out}}}|g},
    \label{eq:I_rixs}
\end{align}
where $\bm{q}$ and $\hbar\omega$ are the momentum and energy transfers, $\ket{g}$ and $E_{g}$ are the ground state and its energy of the system's Hamiltonian $\hat{H}$, $\Gamma$ is the lifetime broadening, $\bm{\epsilon}_{\mathrm{in}}^{(X)}$ is the incoming right-circular ($X=$ RCP) and left-circular polarization ($X=$ LCP) of the x-ray, and $\hat{R}_{\bm{q},\bm{\epsilon}_{\mathrm{in}},\bm{\epsilon}_{\mathrm{out}}}\propto(\bm{\epsilon}_{\mathrm{out}}^{*}\times\bm{\epsilon}_{\mathrm{in}})\cdot\sum_{\bm{r}}\hat{\bm{S}}_{\bm{r}}\mathrm{e}^{\mathrm{i}\bm{q}\cdot\bm{r}}$ is the effective transition operator under spherical symmetry. Here, we neglect the constant and higher-order polynomial terms in $\hat{R}_{\bm{q},\bm{\epsilon}_{\mathrm{in}},\bm{\epsilon}_{\mathrm{out}}}$, which are not relevant to our analysis. Following first-principles calculations~\cite{Udvardi.L_etal.Phys.-Rev.-B2006}, we use $S=1.945$, $J_{0}=6.15\ \mathrm{meV}$, $J_{1}=4.39\ \mathrm{meV}$, $J_{2}=1.45\ \mathrm{meV}$, $J_{3}=0.180\ \mathrm{meV}$, and $\Lambda=0.175\ \mathrm{meV}$, together with a helical magnetic period of $N_m=7$. To calculate (\ref{eq:I_rixs}), we employ the linear spin-wave theory and average over the outgoing light polarizations $\bm{\epsilon}_{\mathrm{out}}$ with $\Gamma=10\ \mathrm{meV}$ (Supplementary Information).

\section*{Data availability}
Raw data for all figures in this paper and the supplementary materials are available at Zenodo.

\section*{Code availability}
The numerical codes used to generate the results in this work are available at Zenodo.

\section*{Acknowledgements}
We thank T. Sasaki for the contribution to the sample growth. We also thank K. Inaba and D. Atkinson for enlightening discussions.
This work was supported by Grants-in-Aid for Scientific Research from JSPS (KAKENHI) (Nos. JP22K13994, JP23H00232, JP26H00621, JP26H00635, JP25K00014, JP26K01370, JP26K01374, and JP26K00627), JST FOREST (Nos. JPMJFR2572 and JPMJFR256Q), JST PRESTO (No. JPMJPR245A), MEXT Initiative to Establish Next-Generation Novel Integrated Circuit Centers (X-NICS) (No. JPJ011438), and Ensemble Project for Early Career Researchers at Tohoku University. The RIXS experiments were performed using the 2D-RIXS spectrometer at the BL02U of NanoTerasu with the approval of the Japan Synchrotron Radiation Research Institute (JASRI) (Proposal Nos. 2025A9006, 2025A9059, 2025B9019, 2025B9023, 2025B9047, 2026A9018, 2026B9004, 2026B9009, 2026B9017). The XMCD experiments were performed under the approval of the Photon Factory Program Advisory Committee (Proposal No. 2025G608).
The device fabrication was partly carried out at the Cooperative Research and Development Center for Advanced Materials, Institute for Materials Research, Tohoku University.

\section*{Author contributions}
S.S. and H.Suzuki conceived the project. 
S.S., M.I., and T.S. fabricated the MnAu$_2$ thin films. S.S. performed structural and magnetic characterization.
S.S. and T.Y. performed the microfabrication, and S.S. performed electrical measurements with the help of V.K.K., H.M., and Y.O..
S.S. and M.I. performed the XMCD experiment with the help of K.A..
S.S. and H.Suzuki performed the RIXS experiment with the help of H.Suga, D.F., and R.T.. K.Y. and J.M. developed the 2D-RIXS spectrometer. 
M.K. performed the theoretical calculations with the help of C.H..
S.S. analyzed the data. 
S.S., M.K., and H.Suzuki wrote the manuscript with input from all the co-authors. 

\section*{ Competing interests}
The authors declare no competing interests.

\section*{Additional information}
\noindent{\bf Extended data} is available online at [url inserted by publisher].

\noindent{\bf Materials $\&$ Correspondence}
Correspondence and requests for materials should be addressed to Shoya Sakamoto, Masataka Kawano, or Hakuto Suzuki.

\renewcommand{\figurename}{\bf Extended Data Fig.}
\setcounter{figure}{0}

\clearpage
\onecolumngrid

\begin{figure*}
\centering
\makebox[\textwidth][c]{\includegraphics[width=120mm]{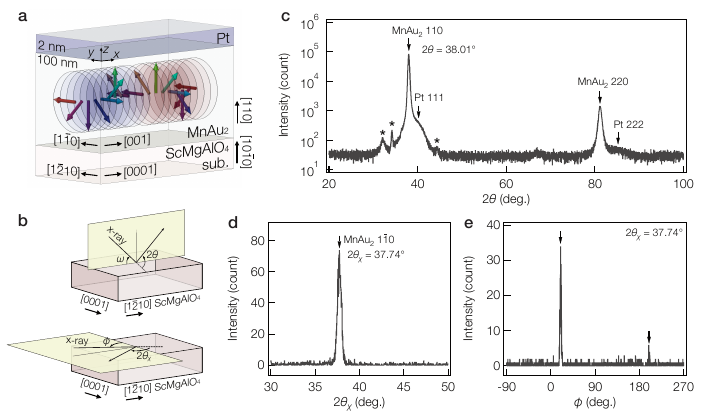}}
\caption{\textbf{Structural characterization via x-ray diffraction (XRD).} 
\textbf{a}, Schematic of the thin-film stacking structure. 
\textbf{b}, Out-of-plane and in-plane XRD measurement geometries. 
\textbf{c}, Representative out-of-plane XRD pattern, showing intense MnAu$_2$ $110$-related peaks alongside much weaker Pt $111$-related peaks from the capping layer. Peaks originating from the substrate are marked with asterisks. 
\textbf{d}, In-plane $2\theta_\chi/\phi$-scan profile highlighting the MnAu$_2$ $1\overline{1}0$ peak. 
\textbf{e}, Azimuthal $\phi$-scan profile recorded at a fixed $2\theta_\chi$ of \SI{37.74}{\degree}, confirming the twofold symmetry of the MnAu$_{2}$ layer.}
\end{figure*}

\clearpage
\begin{figure*}[htbp]
\centering
\makebox[\textwidth][c]{\includegraphics[width=190mm]{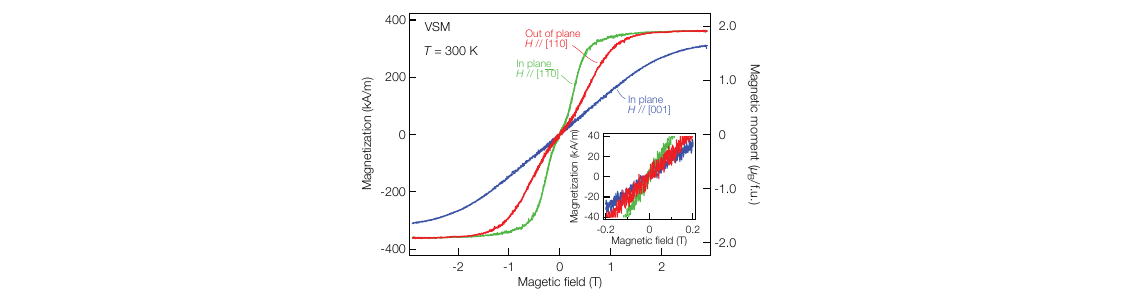}}\caption{\textbf{Magnetization curves.} Magnetization curves measured at room temperature using a vibrating sample magnetometer (VSM). The inset shows an expanded plot around zero magnetic field.} 
\label{figVSM}
\end{figure*}

\clearpage
\begin{figure*}[htbp]
\centering
\makebox[\textwidth][c]{\includegraphics[width=180mm]{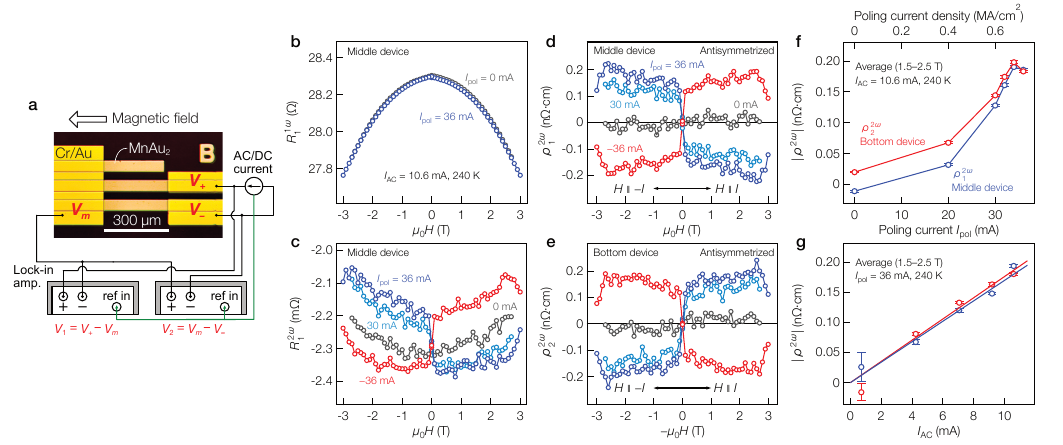}}
\caption{\textbf{Nonreciprocal charge transport of a $\text{MnAu}_2$ thin film.} 
\textbf{a}, Optical microscopy image of the $\text{MnAu}_2$ devices investigated in this study, along with a schematic of the electrical measurement setup. Chirality was controlled by sweeping the magnetic field from 3 T to 0 T while applying a DC current parallel or antiparallel to the field (``poling'' protocol). Among the three $\text{MnAu}_2$ devices, the middle and bottom devices were poled with antiparallel and parallel DC currents, respectively, to stabilize opposite chirality states, while the top device remained chirality-uncontrolled (racemic). To detect this chirality via nonreciprocal transport, AC currents were applied, and the resulting $1\omega$ and $2\omega$ voltages for the middle and bottom devices were measured separately using lock-in amplifiers. 
\textbf{b}, Magnetoresistance curve at 240 K for the middle device before and after poling. 
\textbf{c}, $2\omega$ resistance of the middle device for various poling DC currents. 
\textbf{d, e}, $2\omega$ resistivity for the middle (\textbf{d}) and bottom (\textbf{e}) devices. The data are antisymmetrized with respect to the magnetic field to isolate the field-odd components. 
\textbf{f}, Poling-current dependence of the non-reciprocal resistivity, defined as the average value between 1.5~T and 2.5~T. 
\textbf{g}, AC-current dependence of the non-reciprocal resistivity.}
\end{figure*}

\clearpage
\begin{figure*}[htbp]
\centering
\makebox[\textwidth][c]{\includegraphics[width=180mm]{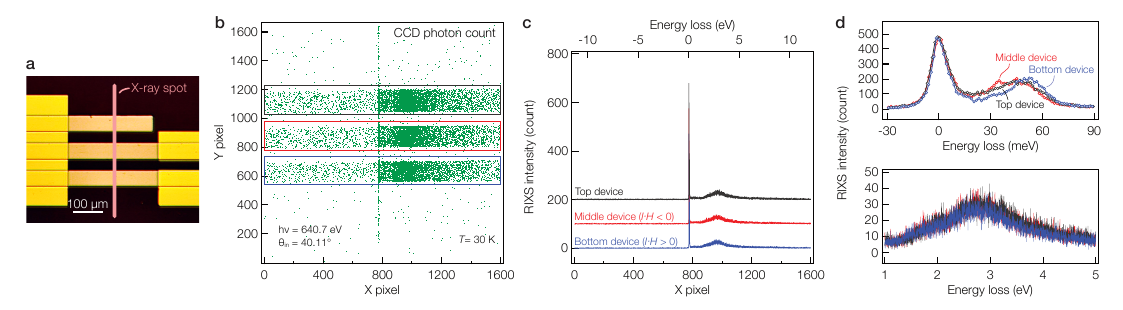}}
\caption{\textbf{Simultaneous measurement of three devices by spatially-resolved 2D-RIXS.} \textbf{a}, Optical microscope image of the sample with a schematically overlaid x-ray beam footprint, which has a large vertical extent ($\sim 400~\mu\text{m}$) and a focused horizontal width ($\sim 0.5~\mu\text{m}$) \cite{Yamamoto.K_etal.J.-Synchrotron-Rad.2026}. \textbf{b}, Representative CCD image, where the $X$- and $Y$-pixels correspond to the scattered x-ray energy and the vertical real-space position matching the optical image in panel \textbf{a}, respectively. This enables simultaneous measurement of all three devices. \textbf{c}, RIXS spectra obtained by summing along the $Y$-pixels for each device, indicated by the corresponding colored boxes in panel \textbf{b}. \textbf{d}, (Top) Low-energy region of the RIXS spectra, which exhibit chirality-dependent magnon excitations. (Bottom) High-energy region (1--5~eV) containing the $d$-$d$ excitations, which exhibit small chirality dependence.}
\label{2drixs}
\end{figure*}

\clearpage
\begin{figure*}[htbp]
\centering
\makebox[\textwidth][c]{\includegraphics[width=180mm]{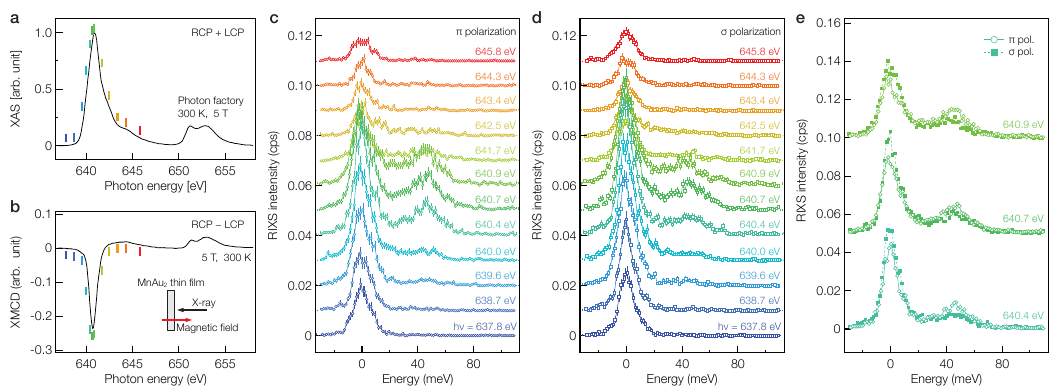}}
\caption{\textbf{Incident energy dependence of RIXS spectra.} 
\textbf{a}, X-ray absorption (XAS) spectrum collected at 300 K under an out-of-plane magnetic field of 5 T. 
\textbf{b}, Corresponding x-ray magnetic circular dichroism (XMCD) spectrum. The inset shows the measurement geometry. 
\textbf{c, d}, RIXS spectra taken with $\pi$ (\textbf{c}) and $\sigma$ (\textbf{d}) linear polarizations at photon energies across the Mn $L_3$ absorption edge. The incident energies are indicated by the vertical bars in \textbf{a} and \textbf{b}. 
\textbf{e}, Comparison of RIXS spectra taken with $\sigma$ and $\pi$ polarizations.} 
\label{hvDep}
\end{figure*}

\clearpage
\begin{figure*}[htbp]
\centering
\makebox[\textwidth][c]{\includegraphics[width=180mm]{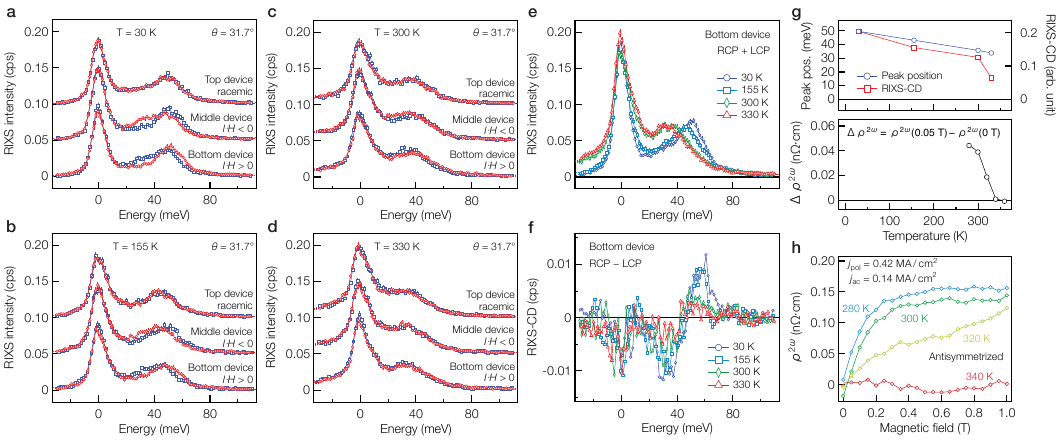}}
\caption{\textbf{Temperature dependence of RIXS spectra and non-reciprocal transport properties.} 
\textbf{a-d}, RIXS spectra of chirality-controlled and uncontrolled devices at various temperatures. Chirality was controlled by sweeping the magnetic field from 3 T to 0 T while applying a DC current parallel or antiparallel to the field. 
\textbf{e}, Polarization-summed RIXS spectra of the bottom device at various temperatures, obtained by summing spectra taken with right- and left-circularly polarized x-rays. 
\textbf{f}, Temperature dependence of the RIXS-CD spectra for the bottom device. 
\textbf{g}, (Top) Temperature dependence of the inelastic peak position extracted from the polarization-averaged spectra in \textbf{e}, and the RIXS-CD intensity, defined as the integrated area of the negative peak around 30 meV. (Bottom) Non-reciprocal resistivity, calculated as the difference between measurements at 0.05 T and 0 T. 
\textbf{h}, Magnetic field dependence of the non-reciprocal resistivity at various temperatures around the N\'eel temperature.}
\end{figure*}

\end{document}


\title{Supplementary Information for\\ Odd-parity chiral magnons probed by circularly polarized x-rays}

\author{Shoya Sakamoto}
\affiliation{Institute for Materials Research, Tohoku University, Sendai 980-8577, Japan}
\affiliation{Center for Science and Innovation in Spintronics, Tohoku University, Sendai 980-8577, Japan}

\author{Masataka Kawano}
\affiliation{Department of Basic Science, University of Tokyo, Tokyo 153-8902, Japan}

\author{Hidetoshi Masuda}
\affiliation{Institute for Materials Research, Tohoku University, Sendai 980-8577, Japan}
\affiliation{Center for Science and Innovation in Spintronics, Tohoku University, Sendai 980-8577, Japan}

\author{Kohei Yamamoto}
\affiliation{NanoTerasu Center, National Institutes for Quantum Science and Technology, 468-1, Aoba, Aramaki, Aoba-ku, Sendai, Miyagi, 980-8572, Japan}

\author{Masaki Ishida}
\affiliation{Institute for Materials Research, Tohoku University, Sendai 980-8577, Japan}

\author{Varun K. Kushwaha}
\affiliation{Institute for Materials Research, Tohoku University, Sendai 980-8577, Japan}

\author{Takumi Yamazaki}
\affiliation{Institute for Materials Research, Tohoku University, Sendai 980-8577, Japan}

\author{Hiroki Suga}
\affiliation{Japan Synchrotron Radiation Research Institute (JASRI), 468-1, Aramaki Aza Aoba, Sendai, Miyagi, 980-8572, Japan}

\author{Daniel Foster}
\affiliation{Japan Synchrotron Radiation Research Institute (JASRI), 468-1, Aramaki Aza Aoba, Sendai, Miyagi, 980-8572, Japan}

\author{Rei Tanabe}
\affiliation{Japan Synchrotron Radiation Research Institute (JASRI), 468-1, Aramaki Aza Aoba, Sendai, Miyagi, 980-8572, Japan}

\author{Kenta Amemiya}
\affiliation{Institute of Materials Structure Science, KEK, Ibaraki 305-0801, Japan}

\author{Jun Miyawaki}
\affiliation{NanoTerasu Center, National Institutes for Quantum Science and Technology, 468-1, Aoba, Aramaki, Aoba-ku, Sendai, Miyagi, 980-8572, Japan}

\author{Chisa Hotta}
\affiliation{Department of Basic Science, University of Tokyo, Tokyo 153-8902, Japan}

\author{Yoshinori Onose}
\affiliation{Institute for Materials Research, Tohoku University, Sendai 980-8577, Japan}
\affiliation{Center for Science and Innovation in Spintronics, Tohoku University, Sendai 980-8577, Japan}

\author{Takeshi Seki}
\affiliation{Institute for Materials Research, Tohoku University, Sendai 980-8577, Japan}
\affiliation{Center for Science and Innovation in Spintronics, Tohoku University, Sendai 980-8577, Japan}
\affiliation{International Center for Synchrotron Radiation Innovation Smart (SRIS), Tohoku University, Sendai 980-8577, Japan}

\author{Hakuto Suzuki}
\affiliation{Frontier Research Institute for Interdisciplinary Sciences (FRIS), Tohoku University, Sendai 980-8578, Japan}
\affiliation{Institute of Multidisciplinary Research for Advanced Materials (IMRAM), Tohoku University, Sendai 980-8577, Japan}

\maketitle

\section{\NoCaseChange{Odd-parity magnetism in helimagnetic states}}
Following Ref.~\cite{Xiao.Z_etal.Phys.-Rev.-X2024}, we first show that the symmetries of coplanar helimagnetic states impose an odd-parity constraint on the momentum-space spin texture of Bloch states, irrespective of their magnetic periodicity and without requiring $[\mathcal{T}||\tau]$ symmetry. MnAu$_{2}$ exhibits a helimagnetic order with spins confined to the $ab$ plane. The magnetic structure is then invariant under time reversal combined with a spin-space rotation by $\pi$ about the $c$ axis, denoted by $[\mathcal{T}U_{c}(\pi)||E]$. For simplicity, we assume a commensurate helimagnetic order. In momentum space, this symmetry imposes the relation
\begin{equation}
(s^{a}(-\bm{k}),s^{b}(-\bm{k}),s^{c}(-\bm{k}))=(s^{a}(\bm{k}),s^{b}(\bm{k}),-s^{c}(\bm{k})),
\label{TU}
\end{equation}
where $s^{\mu}(\bm{k})$ is the $\mu$ ($=a,b,c$) component of the spin expectation value for a given Bloch state and $\bm{k}$ is the wave vector in the first magnetic Brillouin zone. The magnetic structure is also invariant under a spin-space rotation by the helical angle $\phi$ about the $c$ axis combined with a real-space translation by $\bm{t}$, denoted by $[U_{c}(\phi)||\bm{t}]$, where $\bm{t}=(1/2,1/2,1/2)$ with the lattice constants set to unity (see Fig. 2a of the main text). This symmetry yields the relation
\begin{equation}
    (s^{a}(\bm{k}),s^{b}(\bm{k}),s^{c}(\bm{k}))=(s^{a}(\bm{k})\cos\phi-s^{b}(\bm{k})\sin\phi,s^{b}(\bm{k})\cos\phi+s^{a}(\bm{k})\sin\phi,s^{c}(\bm{k})),
\end{equation}
which requires $s^{a}(\bm{k})=s^{b}(\bm{k})=0$. Combining this constraint with Eq.~(\ref{TU}), the only symmetry-allowed spin component, $s^{c}(\bm{k})$, satisfies the odd-parity relation $s^{c}(-\bm{k})=-s^{c}(\bm{k})$. We emphasize that a similar derivation holds for any nonzero helical angle $\phi$, as discussed in Ref.~\cite{Xiao.Z_etal.Phys.-Rev.-X2024}. Therefore, odd-parity spin texture is universally realized in coplanar helimagnets, irrespective of whether the magnetic period is an even or odd integer. The combination of these two symmetries corresponds to type-I and case-(iii), in the classification of Ref.~\cite{Luo.X_etal.Newton2026}.

\begin{figure*}[t]
\makebox[\textwidth][c]{\includegraphics[width=180mm]{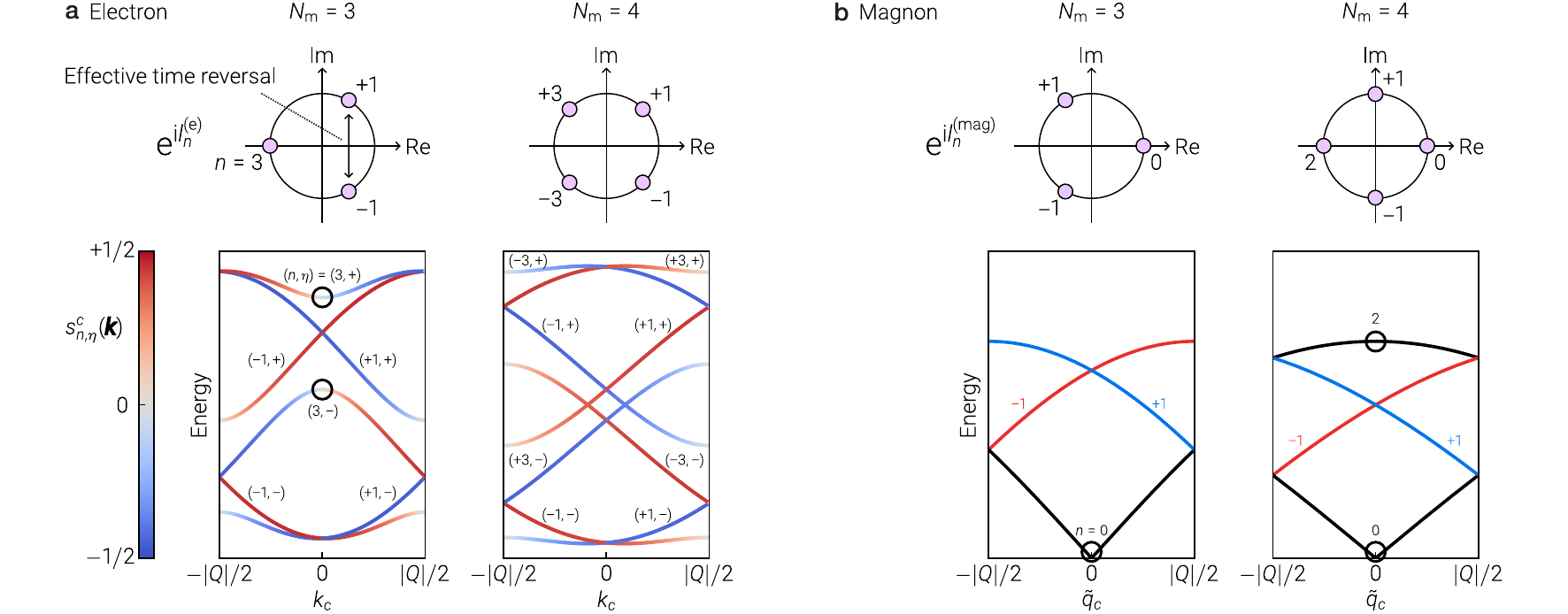}}
\caption{\textbf{Odd-parity splitting in coplanar helimagnetic states.} \textbf{a}-\textbf{b}, Representative band structure of (\textbf{a}) electrons and (\textbf{b}) magnons in coplanar helimagnetic states with magnetic periods $N_{\mathrm{m}}=3$ and $N_{\mathrm{m}}=4$. The upper panels show the phase associated with the pseudo-angular momentum in the complex plane. The symmetry $[\mathcal{T}U_{c}(\pi)||E]$ relates bands with opposite pseudo-angular momenta (upper and lower half-planes), forming effective time-reversal pairs that are degenerate at the $\Gamma$ point. The phase $0$ or $\pi$ (on the real axis) corresponds to an unpaired band. The difference in the electron and magnon phase patterns originates from the spinor nature of electrons, which introduces an additional phase shift $\bm{Q}\cdot\bm{t}/2$. The lower panels show representative band structures along the $c$ axis. The electronic bands are colored according to the spin expectation value $s_{n,\eta}^{c}(\bm{k})$, as indicated by the color bar. The magnon band with pseudo-angular momentum $l_{+1}^{(\mathrm{mag})}$ ($l_{-1}^{(\mathrm{mag})}$) is shown in blue (red). Open circles indicate unpaired, nondegenerate bands at the $\Gamma$ point.}
\label{Fig_SM}
\end{figure*}

Using a symmetry analysis similar to that in Ref.~\cite{kudasov2024prb}, we further demonstrate that electronic bands in coplanar helimagnetic states exhibit odd-parity spin splitting for both odd and even magnetic periodicities. We assume a magnetic period of $N_{\mathrm{m}}$ layers, characterized by $\bm{Q}=(0,0,Q)$ with $Q=2\phi=\pm4\pi/N_{\mathrm{m}}$. Let $H(\bm{k})$ be the $2N_{\mathrm{m}}\times2N_{\mathrm{m}}$ single-particle Hamiltonian of electrons. The symmetry $[U_{c}(\phi)||\bm{t}]$ requires that $H(\bm{k})$ commutes with its matrix representation $W_{[U_{c}(\phi)||\bm{t}]}^{(\mathrm{e})}(\bm{k})=\mathrm{e}^{\mathrm{i}\bm{k}\cdot\bm{t}}[\mathrm{e}^{\mathrm{i}(\phi/2)\sigma^{c}}\otimes\Pi_{N_{\mathrm{m}}}]$, where $\sigma^{\mu}$ ($\mu=0,a,b,c$) is the unit and Pauli matrices acting on spin space and $\Pi_{N_{\mathrm{m}}}$ is the $N_{\mathrm{m}}\times N_{\mathrm{m}}$ permutation matrix representing a translation by one layer. Then the eigenstates of $H(\bm{k})$, denoted by $\bm{v}_{n,\eta}(\bm{k})$, can be classified according to the eigenvalues of $W_{[U_{c}(\phi)||\bm{t}]}^{(\mathrm{e})}(\bm{k})$ as
\begin{align}
    W_{[U_{c}(\phi)||\bm{t}]}^{(\mathrm{e})}(\bm{k})\bm{v}_{n,\eta}(\bm{k})=\mathrm{e}^{\mathrm{i}(\bm{k}\cdot\bm{t}+l_{n}^{{(\mathrm{e})}})}\bm{v}_{n,\eta}(\bm{k}).
\end{align}
Here, we introduce a pseudo-angular momentum of electrons $l_{n}^{(\mathrm{e})}=n\bm{Q}\cdot\bm{t}/2$ with odd-integer $n=\pm1,\pm3,\ldots,\pm(N_{\mathrm{m}}-2),N_{\mathrm{m}}$ for odd $N_{\mathrm{m}}$ and $n=\pm1,\pm3,\ldots,\pm(N_{\mathrm{m}}-1)$ for even $N_{\mathrm{m}}$~\cite{zhang2015prl,zhang2022prr}. The index $\eta=\pm$ distinguishes the upper and lower bands with the same $n$. This two-fold structure can be understood from the double root of a characteristic polynomial $\det[\lambda I-W_{[U_{c}(\phi)||\bm{t}]}^{(\mathrm{e})}(\bm{k})]=\prod_{n}(\lambda-\mathrm{e}^{\mathrm{i}(\bm{k}\cdot\bm{t}+l_{n}^{{(\mathrm{e})}})})^{2}$. The matrix representation of the symmetry $[\mathcal{T}U_{c}(\pi)||E]$ is given by $W_{[\mathcal{T}U_{c}(\pi)||E]}^{(\mathrm{e})}=[\sigma^{a}\otimes I_{N_{\mathrm{m}}}]K$, where $I_{N_{\mathrm{m}}}$ is the $N_{\mathrm{m}}\times N_{\mathrm{m}}$ identity matrix and $K$ denotes complex conjugation. This symmetry relates eigenstates with opposite pseudo-angular momenta as
\begin{align}
    \varepsilon_{n,\eta}(\bm{k})&=\varepsilon_{-n,\eta}(-\bm{k}),
    \label{eq:odd-parity-condition}\\
    \bm{v}_{n,\eta}(\bm{k})&=e^{\mathrm{i}\zeta_{n,\eta}(\bm{k})}W_{[\mathcal{T}U_{c}(\pi)||E]}^{(\mathrm{e})}\bm{v}_{-n,\eta}(-\bm{k}),
\end{align}
where $\varepsilon_{n,\eta}(\bm{k})$ is the eigenvalue of $H(\bm{k})$ representing the energy band and $\zeta_{n,\eta}(\bm{k})$ is an arbitrary phase. Therefore, for $n\neq N_{\mathrm{m}}$, the two states with opposite pseudo-angular momenta are related by an effective time-reversal operation $W_{[\mathcal{T}U_{c}(\pi)||E]}^{(\mathrm{e})}$, and in particular, they are orthogonal at the $\Gamma$ point. Representative band structures for $N_{\mathrm{m}}=3$ and $N_{\mathrm{m}}=4$ are shown in Fig.~\ref{Fig_SM}a. The spin expectation value is defined as $\bm{s}_{n,\eta}(\bm{k})=(1/2)\bm{v}_{n,\eta}^{\dagger}(\bm{k})[\bm{\sigma}\otimes I_{N_{\mathrm{m}}}]\bm{v}_{n,\eta}(\bm{k})$. As we discussed above, the symmetry $[U_{c}(\phi)||\bm{t}]$ restricts the spin to the $c$ axis, and $[\mathcal{T}U_{c}(\pi)||E]$ imposes $s_{n,\eta}^{c}(\bm{k})=-s_{-n,\eta}^{c}(-\bm{k})$. Together with Eq.~(\ref{eq:odd-parity-condition}), we obtain the type-I odd-parity spin splitting. When the system additionally preserves the symmetry $[\mathcal{T}U_{c}(\pi)||U_{c}(\pi)]$, the energy bands are even in $k_{a}$ and $k_{b}$ but odd in $k_{c}$. The symmetry-allowed leading contribution of the spin splitting is then linear in $k_{c}$ near the $\Gamma$ point, $\varepsilon_{n,\eta}(\bm{k})-\varepsilon_{-n,\eta}(\bm{k})\propto k_{c}$, indicating a $p$-wave spin splitting.

\section{\NoCaseChange{Odd-parity magnons in helimagnetic states}}
We extend the symmetry analysis in the preceding section to the magnon bands in MnAu$_{2}$. The Holstein--Primakoff transformation rewrites the spin operator $\hat{\bm{S}}_{\bm{r}}$ in terms of bosonic operators $\hat{b}_{\bm{r}}$ representing magnons as~\cite{holstein1940pr}
\begin{align}
    \hat{\bm{S}}_{\bm{r}}\simeq\sqrt{S}(\hat{b}_{\bm{r}}\bm{e}_{\bm{r}}^{-}+\mathrm{H.c.})+(S-\hat{b}_{\bm{r}}^{\dagger}\hat{b}_{\bm{r}})\bm{e}_{\bm{r}}^{C},
    \label{eq:HPtr}
\end{align}
where $\bm{e}_{\bm{r}}^{\pm}=(1/\sqrt{2})(\bm{e}_{\bm{r}}^{A}\pm\mathrm{i}\bm{e}_{\bm{r}}^{B})$ and $\{\bm{e}_{\bm{r}}^{A}$, $\bm{e}_{\bm{r}}^{B}$, $\bm{e}_{\bm{r}}^{C}\}$ is the local orthonormal basis defined as $\bm{e}_{\bm{r}}^{A}=\bm{e}^{c}$, $\bm{e}_{\bm{r}}^{B}=\bm{e}^{a}\sin Qr_{c}-\bm{e}^{b}\cos Qr_{c}$, and $\bm{e}_{\bm{r}}^{C}=\bm{e}^{a}\cos Qr_{c}+\bm{e}^{b}\sin Qr_{c}$ with $r_{\mu}=\bm{r}\cdot\bm{e}_{\mu}$ ($\mu=a,b,c$). The unit vector $\bm{e}_{\bm{r}}^{C}$ points along the spin direction of the ground state at the site $\bm{r}$. We also introduce the Fourier transformation of $\hat{b}_{\bm{r}}$ for $\bm{r}$ in the $\ell$-th sublattice ($\ell=1,2,\cdots,N_{\mathrm{m}}$) as
\begin{align}
    \hat{b}_{\bm{r}}=\frac{1}{\sqrt{N/N_{\mathrm{m}}}}\sum_{\tilde{\bm{q}}}\hat{b}_{\tilde{\bm{q}},\ell}\mathrm{e}^{\mathrm{i}\tilde{\bm{q}}\cdot\bm{r}},
    \label{eq:fourier}
\end{align}
where $N$ is the number of sites and $\tilde{\bm{q}}$ is the wave vector in the first magnetic Brillouin zone. The sublattice index $\ell$ is assigned sequentially along the $c$-axis. We ignore constant terms and magnon-magnon interaction terms, which are expected to be irrelevant at low energies. The spin Hamiltonian $\hat{H}$ is then reduced to the quadratic form
\begin{align}
    \hat{H}\simeq\frac{1}{2}\sum_{\tilde{\bm{q}}}\hat{\Phi}_{\tilde{\bm{q}}}^{\dagger}H_{\mathrm{BdG}}(\tilde{\bm{q}})\hat{\Phi}_{\tilde{\bm{q}}},
    \label{eq:H_lsw}
\end{align}
with $\hat{\Phi}_{\tilde{\bm{q}}}=(\hat{b}_{\tilde{\bm{q}},1},\ldots,\hat{b}_{\tilde{\bm{q}},N_{\mathrm{m}}},\hat{b}_{-\tilde{\bm{q}},1}^{\dagger},\ldots,\hat{b}_{-\tilde{\bm{q}},N_{\mathrm{m}}}^{\dagger})^{T}$ and $2N_{\mathrm{m}}\times 2N_{\mathrm{m}}$ bosonic Bogoliubov-de Gennes Hamiltonian $H_{\mathrm{BdG}}(\tilde{\bm{q}})$. The diagonalization of $[\tau^{c}\otimes I_{N_{\mathrm{m}}}]H_{\mathrm{BdG}}(\tilde{\bm{q}})$ gives the magnon bands $\hbar\omega_{n}(\tilde{\bm{q}})$ and corresponding eigenstates $\bm{u}_{n}(\tilde{\bm{q}})$, where $\tau^{\mu}$ ($\mu=0,a,b,c$) is the unit and Pauli matrices acting on the particle-hole space.

The symmetry operation $[U_{c}(\phi)||\bm{t}]$ is reduced to a translation of magnons, $\hat{b}_{\bm{r}}\to\hat{b}_{\bm{r}+\bm{t}}$, and its matrix representation is given by $W_{[U_{c}(\phi)||\bm{t}]}^{(\mathrm{mag})}(\tilde{\bm{q}})=\mathrm{e}^{\mathrm{i}\tilde{\bm{q}}\cdot\bm{t}}[\tau^{0}\otimes\Pi_{N_{\mathrm{m}}}]$. Since $H_{\mathrm{BdG}}(\tilde{\bm{q}})$ commutes with $W_{[U_{c}(\phi)||\bm{t}]}^{(\mathrm{mag})}(\tilde{\bm{q}})$, the magnon eigenstates can be classified according to its eigenvalues as
\begin{align}
    W_{[U_{c}(\phi)||\bm{t}]}^{(\mathrm{mag})}(\tilde{\bm{q}})\bm{u}_{n}(\tilde{\bm{q}})=\mathrm{e}^{\mathrm{i}(\tilde{\bm{q}}\cdot\bm{t}+l_{n}^{(\mathrm{mag})})}\bm{u}_{n}(\tilde{\bm{q}}),
\end{align}
where $l_{n}^{(\mathrm{mag})}=n\bm{Q}\cdot\bm{t}$ is the pseudo-angular momentum of magnons with integer $n=0,\pm1,\pm2,\ldots,\pm(N_{\mathrm{m}}-1)/2$ for odd $N_{\mathrm{m}}$ and $n=0,\pm1,\pm2,\ldots,\pm(N_{\mathrm{m}}/2-1),N_{\mathrm{m}}/2$ for even $N_{\mathrm{m}}$. The matrix representation of the symmetry $[\mathcal{T}U_{c}(\pi)||E]$ is $W_{[\mathcal{T}U_{c}(\pi)||E]}^{(\mathrm{mag})}=[\tau^{0}\otimes I_{N_{\mathrm{m}}}]K$, which relates magnon eigenstates with opposite pseudo-angular momenta as
\begin{align}
    \omega_{n}(\tilde{\bm{q}})&=\omega_{-n}(-\tilde{\bm{q}}),\\
    \bm{u}_{n}(\tilde{\bm{q}})&=e^{\mathrm{i}\zeta_{n}(\tilde{\bm{q}})}W_{[\mathcal{T}U_{c}(\pi)||E]}^{(\mathrm{mag})}\bm{u}_{-n}(-\tilde{\bm{q}}),
\end{align}
where $\zeta_{n}(\tilde{\bm{q}})$ is an arbitrary phase. The energy difference between magnon bands with opposite pseudo-angular momenta at the same $\tilde{\bm{q}}$, $\omega_{n}(\tilde{\bm{q}})-\omega_{-n}(\tilde{\bm{q}})$, is odd under $\tilde{\bm{q}}\rightarrow-\tilde{\bm{q}}$. Therefore, the magnon bands exhibit odd-parity splitting, analogous to the electronic bands. Representative magnon bands are shown in Fig.~\ref{Fig_SM}b. The additional symmetry $[\mathcal{T}U_{c}(\pi)||U_{c}(\pi)]$ indicates $p$-wave splitting as in the case of electrons.

The electronic and magnon bands have different numbers of unpaired bands at the $\Gamma$ point (see Fig.~\ref{Fig_SM}). This difference originates from their distinct transformation properties under spin rotations. Electronic states are spinors and acquire a minus sign under a $2\pi$ spin rotation, whereas magnons are integer-spin fluctuations and remain invariant under the same rotation. Therefore, the symmetry operation $[U_{c}(\phi)||\bm{t}]$ introduces an additional shift $\bm{Q}\cdot\bm{t}/2$ in the pseudo-angular momentum of electrons, which modifies the pairing structure of the bands.

\section{\NoCaseChange{Linear spin-wave theory}}
The spin Hamiltonian of MnAu$_2$ can be explicitly written as
\begin{align}
    \hat{H}&=-J_{0}\sum_{\bm{r}}\sum_{\mu=a,b}\hat{\bm{S}}_{\bm{r}}\cdot\hat{\bm{S}}_{\bm{r}+\bm{e}_{\mu}}-\frac{J_{1}}{4}\sum_{\bm{r}}\sum_{\eta_{a},\eta_{b}=\pm}\hat{\bm{S}}_{\bm{r}}\cdot\hat{\bm{S}}_{\bm{r}+(\eta_{a}\bm{e}_{a}+\eta_{b}\bm{e}_{b}+\bm{e}_{c})/2}+J_{2}\sum_{\bm{r}}\hat{\bm{S}}_{\bm{r}}\cdot\hat{\bm{S}}_{\bm{r}+\bm{e}_{c}}\nonumber\\
    &\qquad+\frac{J_{3}}{4}\sum_{\bm{r}}\sum_{\eta_{a},\eta_{b}=\pm}\hat{\bm{S}}_{\bm{r}}\cdot\hat{\bm{S}}_{\bm{r}+(\eta_{a}\bm{e}_{a}+\eta_{b}\bm{e}_{b}+3\bm{e}_{c})/2}+\Lambda\sum_{\bm{r}}(\hat{S}_{\bm{r}}^{c})^{2},
    \label{eq:H-detail}
\end{align}
where $\{\bm{e}_{a},\bm{e}_{b},\bm{e}_{c}\}$ and $\{\bm{e}^{a},\bm{e}^{b},\bm{e}^{c}\}$ are orthonormal bases in real space and spin space. We set the lattice constants to unity in both the $ab$-plane and the $c$-axis, which will be restored as $a=b=3.37$ \AA, and $c=8.76$ \AA~\cite{Glasbrenner.J_etal.Phys.-Rev.-B2014} when we compare the theoretical results with the experimental data. Exchange interactions not explicitly included in the model are effectively taken into account through the couplings in Eq.~(\ref{eq:H-detail}). The parameters from the first-principles calculations~\cite{Udvardi.L_etal.Phys.-Rev.-B2006} are rescaled by $1/S(S+1)$ to account for the spin normalization. We assume the commensurate helical magnetic order, and choose $\bm{e}_{a}$ and $\bm{e}_{b}$ as the first two primitive magnetic translation vectors, and the third is $(\bm{e}_{a}+\bm{e}_{b}+N_{\mathrm{m}}\bm{e}_{c})/2$ for odd $N_{\mathrm{m}}$ and $N_{\mathrm{m}}\bm{e}_{c}/2$ for even $N_{\mathrm{m}}$. The corresponding reciprocal lattice vectors are $\bm{d}_{a}=2\pi\bm{e}_{a}-(|Q|/2)\bm{e}_{c}$, $\bm{d}_{b}=2\pi\bm{e}_{b}-(|Q|/2)\bm{e}_{c}$, and $\bm{d}_{c}=|Q|\bm{e}_{c}$ for odd $N_{\mathrm{m}}$, whereas $\bm{d}_{a}=2\pi\bm{e}_{a}$, $\bm{d}_{b}=2\pi\bm{e}_{b}$, and $\bm{d}_{c}=|Q|\bm{e}_{c}$ for even $N_{\mathrm{m}}$. The first magnetic Brillouin zone is defined accordingly.

We apply the linear spin-wave theory to the Hamiltonian (\ref{eq:H-detail}) in order to obtain the magnon bands and corresponding eigenstates in the helical magnetic order~\cite{kataoka1987jpsj}. The Holstein--Primakoff transformation (\ref{eq:HPtr}) and Fourier transformation (\ref{eq:fourier}) lead to the quadratic magnon Hamiltonian (\ref{eq:H_lsw}) with
\begin{align}
    H_{\mathrm{BdG}}(\tilde{\bm{q}})=
    \begin{pmatrix}
        \Xi(\tilde{\bm{q}}) & \Delta(\tilde{\bm{q}})\\
        \Delta^{*}(-\tilde{\bm{q}}) & \Xi^{*}(-\tilde{\bm{q}})
    \end{pmatrix}
    ,
\end{align}
where $\Xi(\tilde{\bm{q}})$ and $\Delta(\tilde{\bm{q}})$ are the $N_{\mathrm{m}}\times N_{\mathrm{m}}$ matrices defined as
\begin{align}
    \Xi_{\ell,\ell'}(\tilde{\bm{q}})&=\left[2(2J_{0}+J_{1}\cos(Q/2)-J_{2}\cos Q-J_{3}\cos(3Q/2))S+\Lambda S-2J_{0}S\sum_{\mu=a,b}\cos \tilde{q}_{\mu}\right]\delta_{\ell,\ell'}\nonumber\\
    &\quad-J_{1}S\frac{1+\cos(Q/2)}{8}\sum_{\eta_{a},\eta_{b}}\left(\mathrm{e}^{\mathrm{i}(\eta_{a}\tilde{q}_{a}+\eta_{b}\tilde{q}_{b}+\tilde{q}_{c})/2}\delta_{\ell',\ell+1}+\mathrm{e}^{-\mathrm{i}(\eta_{a}\tilde{q}_{a}+\eta_{b}\tilde{q}_{b}+\tilde{q}_{c})/2}\delta_{\ell',\ell-1}\right)\nonumber\\
    &\quad+J_{2}S\frac{1+\cos Q}{2}\left(\mathrm{e}^{\mathrm{i}\tilde{q}_{c}}\delta_{\ell',\ell+2}+\mathrm{e}^{-\mathrm{i}\tilde{q}_{c}}\delta_{\ell',\ell-2}\right)\nonumber\\
    &\quad+J_{3}S\frac{1+\cos(3Q/2)}{8}\sum_{\eta_{a},\eta_{b}}\left(\mathrm{e}^{\mathrm{i}(\eta_{a}\tilde{q}_{a}+\eta_{b}\tilde{q}_{b}+3\tilde{q}_{c})/2}\delta_{\ell',\ell+3}+\mathrm{e}^{-\mathrm{i}(\eta_{a}\tilde{q}_{a}+\eta_{b}\tilde{q}_{b}+3\tilde{q}_{c})/2}\delta_{\ell',\ell-3}\right),\\ 
    \Delta_{\ell,\ell'}(\tilde{\bm{q}})&=\Lambda S\delta_{\ell,\ell'}-J_{1}S\frac{1-\cos(Q/2)}{8}\sum_{\eta_{a},\eta_{b}}\left(\mathrm{e}^{\mathrm{i}(\eta_{a}\tilde{q}_{a}+\eta_{b}\tilde{q}_{b}+\tilde{q}_{c})/2}\delta_{\ell',\ell+1}+\mathrm{e}^{-\mathrm{i}(\eta_{a}\tilde{q}_{a}+\eta_{b}\tilde{q}_{b}+\tilde{q}_{c})/2}\delta_{\ell',\ell-1}\right)\nonumber\\
    &\quad+J_{2}S\frac{1-\cos Q}{2}\left(\mathrm{e}^{\mathrm{i}\tilde{q}_{c}}\delta_{\ell',\ell+2}+\mathrm{e}^{-\mathrm{i}\tilde{q}_{c}}\delta_{\ell',\ell-2}\right)\nonumber\\
    &\quad+J_{3}S\frac{1-\cos(3Q/2)}{8}\sum_{\eta_{a},\eta_{b}}\left(\mathrm{e}^{\mathrm{i}(\eta_{a}\tilde{q}_{a}+\eta_{b}\tilde{q}_{b}+3\tilde{q}_{c})/2}\delta_{\ell',\ell+3}+\mathrm{e}^{-\mathrm{i}(\eta_{a}\tilde{q}_{a}+\eta_{b}\tilde{q}_{b}+3\tilde{q}_{c})/2}\delta_{\ell',\ell-3}\right).
\end{align}
Here, we assume the periodicity of the sublattice index $\ell\leftrightarrow\ell+N_{\mathrm{m}}$. The diagonalization of $[\tau^{c}\otimes I_{N_{\mathrm{m}}}]H_{\mathrm{BdG}}(\tilde{\bm{q}})$ gives the magnon bands and corresponding eigenstates as
\begin{align}
    \hbar\omega_{n}(\tilde{\bm{q}})=\sqrt{(\xi_{0}(\tilde{\bm{q}})+\xi_{n,+}(\tilde{\bm{q}}))^{2}-(\Lambda S+\xi_{n,-}(\tilde{\bm{q}}))^{2}},
\end{align}
\begin{align}
    \bm{u}_{n}(\tilde{\bm{q}})=\left(u_{n,1}(\tilde{\bm{q}}),u_{n,2}(\tilde{\bm{q}}),\ldots,u_{n,2N_{\mathrm{m}}}(\tilde{\bm{q}})\right)^{T},
\end{align}
\begin{align}
    u_{n,\ell}(\tilde{\bm{q}})=
    \begin{cases}
        (1/\sqrt{N_{\mathrm{m}}})\mathrm{e}^{-\mathrm{i}nQ(\ell/2)}\cosh\chi_{n}(\tilde{\bm{q}}) & (\ell=1,2,\ldots,N_{\mathrm{m}})\\
        (1/\sqrt{N_{\mathrm{m}}})\mathrm{e}^{-\mathrm{i}nQ(\ell/2)}\sinh\chi_{n}(\tilde{\bm{q}}) & (\ell=N_{\mathrm{m}}+1,N_{\mathrm{m}}+2,\ldots,2N_{\mathrm{m}})
    \end{cases}
    ,
\end{align}
where
\begin{align}
    \xi_{0}(\tilde{\bm{q}})&=2(2J_{0}+J_{1}\cos(Q/2)-J_{2}\cos Q-J_{3}\cos(3Q/2))S+\Lambda S-2J_{0}S\sum_{\mu=a,b}\cos \tilde{q}_{\mu},
    \label{eq:xi0}\\
    \xi_{n,\pm}(\tilde{\bm{q}})&=-J_{1}S\frac{1\pm\cos(Q/2)}{4}\sum_{\eta_{a},\eta_{b}}\cos\left(\frac{\eta_{a}\tilde{q}_{a}+\eta_{b}\tilde{q}_{b}+\tilde{q}_{c}-nQ}{2}\right)\nonumber\\
    &\quad+J_{2}S(1\pm\cos Q)\cos(\tilde{q}_{c}-nQ)\nonumber\\
    &\quad+J_{3}S\frac{1\pm\cos(3Q/2)}{4}\sum_{\eta_{a},\eta_{b}}\cos\left(\frac{\eta_{a}\tilde{q}_{a}+\eta_{b}\tilde{q}_{b}+3\tilde{q}_{c}-3nQ}{2}\right),
    \label{eq:xinpm}
\end{align}
\begin{align}
    \tanh\chi_{n}(\tilde{\bm{q}})&=\frac{\hbar\omega_{n}(\tilde{\bm{q}})-\xi_{0}(\tilde{\bm{q}})-\xi_{n,+}(\tilde{\bm{q}})}{\Lambda S+\xi_{n,-}(\tilde{\bm{q}})}.
\end{align}
We diagonalize the quadratic Hamiltonian (\ref{eq:H_lsw}) by the Bogoliubov transformation~\cite{colpa1978pa}
\begin{align}
    \hat{b}_{\tilde{\bm{q}},\ell}=\sum_{n}\left(u_{n,\ell}(\tilde{\bm{q}})\hat{\gamma}_{\tilde{\bm{q}},n}+u_{n,N_{\mathrm{m}}+\ell}^{*}(-\tilde{\bm{q}})\hat{\gamma}_{-\tilde{\bm{q}},n}^{\dagger}\right),
\end{align}
with new bosonic operators $\hat{\gamma}_{\tilde{\bm{q}},n}$. Then the Hamiltonian is reduced to a diagonal form
\begin{align}
    \hat{H}\simeq\sum_{\tilde{\bm{q}}}\sum_{n}\hbar\omega_{n}(\tilde{\bm{q}})\left(\hat{\gamma}_{\tilde{\bm{q}},n}^{\dagger}\hat{\gamma}_{\tilde{\bm{q}},n}+\frac{1}{2}\right).
\end{align}
The bosonic operator $\hat{\gamma}_{\tilde{\bm{q}},n}$ ($\hat{\gamma}_{\tilde{\bm{q}},n}^{\dagger}$) annihilates (creates) a magnon with energy $\hbar\omega_{n}(\tilde{\bm{q}})$, and $u_{n,\ell}(\tilde{\bm{q}})$ determines the amplitudes and relative phases of its spin fluctuations on the magnetic sublattices.

The propagation directions of the incident and outgoing photons are given by
\begin{align}
    \bm{e}_{\mathrm{in}}^{Z}&=-\frac{\bm{e}_{a}+\bm{e}_{b}}{\sqrt{2}}\sin\theta-\bm{e}_{c}\cos\theta,\\
    \bm{e}_{\mathrm{out}}^{Z}&=\frac{\bm{e}_{a}+\bm{e}_{b}}{\sqrt{2}}\sin\left(\theta+\frac{\pi}{6}\right)+\bm{e}_{c}\cos\left(\theta+\frac{\pi}{6}\right).
\end{align}
The incident photon energy $640.7$ eV corresponds to a wave number $k_{\mathrm{in}}=0.325$ \AA$^{-1}$. For an energy loss $\hbar\omega$, the outgoing photon wave number is given by $k_{\mathrm{out}}=k_{\mathrm{in}}-\omega/c_{0}$, where $c_{0}$ is the speed of light. The momentum transfer is therefore determined by $\hbar\omega$ and $\theta$ through $\bm{q}=k_{\mathrm{in}}\bm{e}_{\mathrm{in}}^{Z}-k_{\mathrm{out}}\bm{e}_{\mathrm{out}}^{Z}$. From Eq.~(3) and linear spin-wave theory, we obtain the RIXS intensity for the left- and right-circularly polarized incident photons as
\begin{align}
    I_{\mathrm{RIXS}}^{(X)}=A\sum_{n}\frac{|\bm{\epsilon}_{\mathrm{in}}^{(X)}\times\bm{L}_{n}^{*}(\bm{q})|^{2}-|\bm{e}_{\mathrm{out}}^{Z}\cdot(\bm{\epsilon}_{\mathrm{in}}^{(X)}\times\bm{L}_{n}^{*}(\bm{q}))|^{2}}{(\hbar\omega-\hbar\omega_{n}(\tilde{\bm{q}}))^{2}+\Gamma^{2}},
    \label{eq:I_rixs_lsw}
\end{align}
where $A$ is a positive prefactor and $\bm{\epsilon}_{\mathrm{in}}^{(\mathrm{RCP})}=(1/\sqrt{2})(\bm{e}_{\mathrm{in}}^{X}+\mathrm{i}\bm{e}_{\mathrm{in}}^{Y})$ and $\bm{\epsilon}_{\mathrm{in}}^{(\mathrm{LCP})}=(1/\sqrt{2})(\bm{e}_{\mathrm{in}}^{X}-\mathrm{i}\bm{e}_{\mathrm{in}}^{Y})$ are the polarization vectors of the incident light with orthonormal basis $\bm{e}_{\mathrm{in}}^{X}=(1/\sqrt{2})(\bm{e}_{a}-\bm{e}_{b})$, $\bm{e}_{\mathrm{in}}^{Y}=-(1/\sqrt{2})(\bm{e}_{a}+\bm{e}_{b})\cos\theta+\bm{e}_{c}\sin\theta$, and $\bm{e}_{\mathrm{in}}^{Z}$. The complex three-dimensional vector
\begin{align}
    \bm{L}_{n}(\bm{q})=\frac{1}{\sqrt{SN/N_{\mathrm{m}}}}\braket{0|\hat{\bm{S}}_{\bm{q}}|1_{\tilde{\bm{q}},n}},
    \label{eq:Lq-def}
\end{align}
describes the transition amplitude between the magnon vacuum and one-magnon state in band $n$, where $\hat{\bm{S}}_{\bm{q}}=\sum_{\bm{r}}\hat{\bm{S}}_{\bm{r}}\mathrm{e}^{-\mathrm{i}\bm{q}\cdot\bm{r}}$, $\ket{1_{\tilde{\bm{q}},n}}=\hat{\gamma}_{\tilde{\bm{q}},n}^{\dagger}\ket{0}$, and $\ket{0}$ is the vacuum of $\hat{\gamma}_{\tilde{\bm{q}},n}$ magnons. For $\bm{q}=\tilde{\bm{q}}+mQ\bm{e}_{c}$, it is given by
\begin{align}
    \bm{L}_{n}(\bm{q})=
    \begin{cases}
        \sqrt{N_{\mathrm{m}}/2}\mathrm{e}^{\chi_{n}(\tilde{\bm{q}})}\bm{e}^{c} & (n+m=0)\\
        -(\sqrt{N_{\mathrm{m}}}/2)\mathrm{e}^{-\chi_{n}(\tilde{\bm{q}})}(\bm{e}^{a}-\mathrm{i}\bm{e}^{b})/\sqrt{2} & (n+m=+1)\\
        (\sqrt{N_{\mathrm{m}}}/2)\mathrm{e}^{-\chi_{n}(\tilde{\bm{q}})}(\bm{e}^{a}+\mathrm{i}\bm{e}^{b})/\sqrt{2} & (n+m=-1)\\
        \bm{0} & (\text{otherwise})
    \end{cases}
    ,
    \label{eq:Lq}
\end{align}
which determines the polarization dependence of the RIXS intensity and vanishes for RIXS-inactive modes ($n+m\neq0,\pm1$). Band indices and the conditions on $n+m$ are understood modulo $N_{\mathrm{m}}$. The RIXS intensities (\ref{eq:I_rixs_lsw}) for the RCP and LCP x-rays are calculated as $I_{\mathrm{RIXS}}^{(X)}=I_{\mathrm{RIXS}}^{(X,n+m=0)}+I_{\mathrm{RIXS}}^{(X,n+m=+1)}+I_{\mathrm{RIXS}}^{(X,n+m=-1)}$, where
\begin{align}
    I_{\mathrm{RIXS}}^{(\mathrm{RCP},n+m=0)}=I_{\mathrm{RIXS}}^{(\mathrm{LCP},n+m=0)}&=\frac{AN_{\mathrm{m}}}{4}\mathrm{e}^{2\chi_{-m}(\tilde{\bm{q}})}\frac{\cos^{2}\theta+\cos^{2}(\theta+\pi/6)}{(\hbar\omega-\hbar\omega_{-m}(\tilde{\bm{q}}))^{2}+\Gamma^{2}},\\
    I_{\mathrm{RIXS}}^{(\mathrm{RCP},n+m=\pm1)}&=\frac{AN_{\mathrm{m}}}{16}\mathrm{e}^{-2\chi_{\pm1-m}(\tilde{\bm{q}})}\frac{\sin^{2}\theta+[\sin(\theta+\pi/6)\pm1/2]^{2}}{(\hbar\omega-\hbar\omega_{\pm1-m}(\tilde{\bm{q}}))^{2}+\Gamma^{2}},\\
    I_{\mathrm{RIXS}}^{(\mathrm{LCP},n+m=\pm1)}&=\frac{AN_{\mathrm{m}}}{16}\mathrm{e}^{-2\chi_{\pm1-m}(\tilde{\bm{q}})}\frac{\sin^{2}\theta+[\sin(\theta+\pi/6)\mp1/2]^{2}}{(\hbar\omega-\hbar\omega_{\pm1-m}(\tilde{\bm{q}}))^{2}+\Gamma^{2}}.
\end{align}
The RIXS-CD is calculated as
\begin{align}
    I_{\mathrm{RIXS}}^{(\mathrm{RCP})}-I_{\mathrm{RIXS}}^{(\mathrm{LCP})}=\frac{AN_{\mathrm{m}}}{8}\sin\left(\theta+\frac{\pi}{6}\right)\left[\frac{\mathrm{e}^{-2\chi_{1-m}(\tilde{\bm{q}})}}{(\hbar\omega-\hbar\omega_{1-m}(\tilde{\bm{q}}))^{2}+\Gamma^{2}}-\frac{\mathrm{e}^{-2\chi_{-1-m}(\tilde{\bm{q}})}}{(\hbar\omega-\hbar\omega_{-1-m}(\tilde{\bm{q}}))^{2}+\Gamma^{2}}\right].
\end{align}
This expression indicates that the RIXS-CD is present for both even and odd $N_{\mathrm{m}}$ and originates from the $n+m=\pm1$ eigenmodes.

To establish the relation between the transition amplitude $\bm{L}_{n}(\bm{q})$ and semiclassical spin dynamics, we consider a coherent state of a single magnon mode
\begin{align}
    \ket{\psi(0);\tilde{\bm{q}},n}=\mathrm{e}^{-|\psi(0)|^{2}/2}\mathrm{e}^{\psi(0)\hat{\gamma}_{\tilde{\bm{q}},n}^{\dagger}}\ket{0},
    \label{eq:coherent-state}
\end{align}
which satisfies $\hat{\gamma}_{\tilde{\bm{q}},n}\ket{\psi(0);\tilde{\bm{q}},n}=\psi(0)\ket{\psi(0);\tilde{\bm{q}},n}$. Coherent states provide a semiclassical description of spin dynamics. Within the linear spin-wave theory, the state (\ref{eq:coherent-state}) evolves into $\ket{\psi(t);\tilde{\bm{q}},n}$ up to an overall phase, where $\psi(t)=\psi(0)\exp(-\mathrm{i}\omega_{n}(\tilde{\bm{q}})t)$. We choose the time origin such that $\psi(0)$ is real and positive. Up to the first order in $\psi(0)$, the coherent state (\ref{eq:coherent-state}) is approximated as $\ket{\psi(t);\tilde{\bm{q}},n}\simeq\ket{0}+\psi(t)\ket{1_{\tilde{\bm{q}},n}}$, and the time evolution of the spin operator is calculated as
\begin{align}
    \braket{\psi(t);\tilde{\bm{q}},n|\hat{\bm{S}}_{\bm{r}}|\psi(t);\tilde{\bm{q}},n}\simeq\braket{0|\hat{\bm{S}}_{\bm{r}}|0}+2\operatorname{Re}\left[\psi(t)\braket{0|\hat{\bm{S}}_{\bm{r}}|1_{\tilde{\bm{q}},n}}\right].
    \label{eq:time-evolution-spin}
\end{align}
The matrix element $\braket{0|\hat{\bm{S}}_{\bm{r}}|1_{\tilde{\bm{q}},n}}$ in the second term gives the complex amplitude of the elliptical spin precession at site $\bm{r}$. Since the transition amplitude (\ref{eq:Lq-def}) is obtained by taking the sum of these local matrix elements with the phase factor $\mathrm{e}^{-\mathrm{i}\bm{q}\cdot\bm{r}}$, the collective spin precession probed by RIXS is given by
\begin{align}
    \bm{M}_{\mathrm{net}}(t)&=\frac{2}{N/N_{\mathrm{m}}}\sum_{\bm{r}}\operatorname{Re}\left[\psi(t)\braket{0|\hat{\bm{S}}_{\bm{r}}|1_{\tilde{\bm{q}},n}}\mathrm{e}^{-\mathrm{i}\bm{q}\cdot\bm{r}}\right]
    \label{eq:Mnet-def}\\
    &=2\sqrt{\frac{S}{N/N_{\mathrm{m}}}}\operatorname{Re}[\psi(t)\bm{L}_{n}(\bm{q})].
\end{align}
Therefore, a nonzero transition amplitude $\bm{L}_{n}(\bm{q})\neq\bm{0}$ needs a finite net spin moment $\bm{M}_{\mathrm{net}}(t)\neq\bm{0}$. From Eq.~(\ref{eq:Mnet-def}), we obtain $\bm{M}_{\mathrm{net}}(t)$ for $\bm{q}=\tilde{\bm{q}}+mQ\bm{e}_{c}$ as
\begin{align}
    \bm{M}_{\mathrm{net}}(t)=\sum_{\ell=1}^{7}\left[\left(M_{\ell}^{a}\bm{e}^{a}+M_{\ell}^{b}\bm{e}^{b}\right)\sin\left(\omega_{n}(\tilde{\bm{q}})t-\varphi_{\ell}\right)+M^{c}\bm{e}^{c}\cos\left(\omega_{n}(\tilde{\bm{q}})t-\varphi_{\ell}\right)\right],
\end{align}
with $M_{\ell}^{a}=-\sqrt{2S/N}\psi(0)\mathrm{e}^{-\chi_{n}(\tilde{\bm{q}})}\sin Q(\ell/2)$, $M_{\ell}^{b}=\sqrt{2S/N}\psi(0)\mathrm{e}^{-\chi_{n}(\tilde{\bm{q}})}\cos Q(\ell/2)$, $M^{c}=\sqrt{2S/N}\psi(0)\mathrm{e}^{\chi_{n}(\tilde{\bm{q}})}$, and $\varphi_{\ell}=-(n+m)Q(\ell/2)$. Evaluating the sum over the magnetic layers explicitly, we obtain
\begin{align}
    \bm{M}_{\mathrm{net}}(t)=
    \begin{cases}
        N_{\mathrm{m}}M^{c}\bm{e}^{c}\cos(\omega_{n}(\tilde{\bm{q}})t) & (n+m=0)\\
        N_{\mathrm{m}}\sqrt{S/2N}\psi(0)\mathrm{e}^{-\chi_{n}(\tilde{\bm{q}})}[-\bm{e}^{a}\cos(\omega_{n}(\tilde{\bm{q}})t)+\bm{e}^{b}\sin(\omega_{n}(\tilde{\bm{q}})t)] & (n+m=+1)\\
        N_{\mathrm{m}}\sqrt{S/2N}\psi(0)\mathrm{e}^{-\chi_{n}(\tilde{\bm{q}})}[\bm{e}^{a}\cos(\omega_{n}(\tilde{\bm{q}})t)+\bm{e}^{b}\sin(\omega_{n}(\tilde{\bm{q}})t)] & (n+m=-1)\\
        0 & (\text{otherwise})
    \end{cases}
    .
\end{align}
The $n+m=0$ mode produces a linear oscillation of the net spin moment along the $c$ axis, with equal RIXS intensities for the RCP and LCP x-rays, $I_{\mathrm{RIXS}}^{(\mathrm{RCP},n+m=0)}=I_{\mathrm{RIXS}}^{(\mathrm{LCP},n+m=0)}$. By contrast, the $n+m=\pm1$ modes produce circular motions in the $ab$ plane, and their opposite handedness yields $I_{\mathrm{RIXS}}^{(\mathrm{RCP},n+m=\pm1)}\neq I_{\mathrm{RIXS}}^{(\mathrm{LCP},n+m=\pm1)}$.

\bibliography{MnAu2}